\documentclass[pdflatex,sn-nature]{sn-jnl}

\usepackage{graphicx}%
\usepackage{multirow}%
\usepackage{amsmath,amssymb,amsfonts}%
\usepackage{amsthm}%
\usepackage{mathrsfs}%
\usepackage[title]{appendix}%
\usepackage{xcolor}%
\usepackage{textcomp}%
\usepackage{manyfoot}%
\usepackage{booktabs}%
\usepackage{algorithm}%
\usepackage{algorithmicx}%
\usepackage{algpseudocode}%
\usepackage{listings}%

\begin{document}

\title{Foundation force fields as thermodynamic potentials}

\author*[1,2,3]{\fnm{Samuel} \sur{Sahel-Schackis}}\email{samss@slac.stanford.edu}

\author[4]{\fnm{Ken-ichi} \sur{Nomura}}

\author[4]{\fnm{Aiichiro} \sur{Nakano}}

\author[1,5]{\fnm{Matthias F.} \sur{Kling}}

\author[1,2,6]{\fnm{Thomas} \sur{Linker}}

\affil[1]{\orgdiv{Stanford PULSE Institute}, \orgname{SLAC National Accelerator Laboratory}, \orgaddress{\street{2575 Sand Hill Rd}, \city{Menlo Park}, \state{CA}, \postcode{94025}, \country{USA}}}
 
\affil[2]{\orgdiv{Linac Coherent Light Source}, \orgname{SLAC National Accelerator Laboratory}, \orgaddress{\street{2575 Sand Hill Rd}, \city{Menlo Park}, \state{CA}, \postcode{94025}, \country{USA}}}
 
\affil[3]{\orgdiv{Department of Physics}, \orgname{Stanford University}, \orgaddress{\street{382 Via Pueblo Mall}, \city{Stanford}, \state{CA}, \postcode{94305}, \country{USA}}}

\affil[4]{\orgdiv{Collaboratory for Advanced Computing and Simulation}, \orgname{University of Southern California}, \orgaddress{\street{3651 Watt Way}, \city{Los Angeles}, \state{CA}, \postcode{90089},  \country{USA}}}

\affil[5]{\orgdiv{Department of Applied Physics}, \orgname{Stanford University}, \orgaddress{\street{348 Via Pueblo Mall}, \city{Stanford}, \state{CA}, \postcode{94305}, \country{USA}}}

\affil[6]{\orgname{Matter42, Inc.}, \orgaddress{\street{1881 Page Mill Rd Ste 249}, \city{Palo Alto}, \state{CA}, \postcode{94304}, \country{USA}}}

\abstract{Universal machine-learned force fields predict ground-state properties across the periodic table at near density functional theory accuracy. 
However, experiments impose conditions such as added charge, hot electrons, and applied fields, each currently requiring a purpose-built model. 
We introduce DIAL, a Differentiable Input Adapter for Learned potentials, which feeds any number of scalar or vector conditions into a pretrained equivariant network through fine-tuning.
The resulting model is a thermodynamic potential of experimental conditions: its derivatives give the response to each condition, and its mixed derivatives the couplings between them, which separate models cannot capture.
Responses such as polarizability and electronic heat capacity are learned from energies and forces alone.
Couplings such as hot-electron screening in BaTiO$_3$ follow from a single joint model of field and electronic temperature.
DIAL also captures the ultrafast diffraction dynamics of laser-pumped bismuth at constant electronic entropy, charge-induced polarization collapse in BaTiO$_3$, and water's infrared spectrum and temperature-dependent dielectric constant.
This lightweight adapter extends foundation models from ground-state prediction to thermodynamic responses.}


\maketitle

Foundation machine learning force fields simulate atoms across the periodic table at near density functional theory (DFT) accuracy, on the length and time scales of molecular dynamics~\cite{batatia_foundation_2025,wood_uma_2025}. 
Most take only atomic positions and chemical species as inputs, describing a material in the neutral, field-free ground state. 
However, materials are constantly driven away from that state: charging a battery adds electrons, writing a bit to a ferroelectric memory applies a field, and a laser pulse heats the electrons far above the lattice.

Existing machine-learned potentials address these conditions through condition-specific designs.
Total charge and spin are inputs from the outset in SpookyNet, UMA and the eSEN models trained on the OMol25 data set~\cite{unke_spookynet_2021,wood_uma_2025,levine_open_2026}, while MACE-POLAR-1 predicts polarizable charge and spin densities that also respond to external fields~\cite{batatia_mace-polar-1_2026}. 
Electric field potentials obtain polarization, polarizability, and Born effective charges by differentiating a learned energy, either trained on response tensors~\cite{gastegger_machine_2021,falletta_unified_2025,martin_general_2026} or built with field or electrostatic couplings that learn from energies and forces alone~\cite{zhang_universal_2023,zhong_machine_2025}.
Potentials that depend on electronic temperature have been built for warm dense matter and laser-excited solids~\cite{zhang_warm_2020,plettenberg_neural_2023}.
Potentials for electrified interfaces take the electron number or the electrode potential as an input~\cite{pope_differentiable_2026}, and a universal potential has been made a free energy of temperature and pressure~\cite{nam_universal_2026}.
So far, each condition, or combination of conditions, has needed its own bespoke design.

Here we introduce DIAL, a Differentiable Input Adapter for Learned potentials (Fig.~\ref{fig1}a). 
DIAL feeds electronic conditions, scalar or vector, into an existing equivariant force field and fine-tunes it on DFT at only a few condition values. 
In each interaction layer, functions of the scalar conditions scale and shift the scalar ($\ell=0$) channels, as in feature-wise linear modulation~\cite{perez_film_2018}, and a polar vector condition such as an electric field shifts the odd-parity vector ($\ell=1$) channels along itself, so the model stays E(3)-equivariant when atoms and field are transformed together (Fig.~\ref{fig1}b).
The block starts as the identity, like the zero-initialized layers of ControlNet~\cite{zhang_adding_2023}, so training begins at the pretrained model.
The adapted model represents one electronic free energy $F(\mathbf{R};\mathbf{c})$ of positions $\mathbf{R}$ and conditions $\mathbf{c}$ at fixed nuclei. 
Its forces drive molecular dynamics under the imposed conditions.
Its derivatives with respect to $\mathbf{c}$, alone or mixed with $\mathbf{R}$, give the response properties, and the Maxwell relations between them hold by construction.

We demonstrate DIAL for charge on five equivariant backbones, and for spin, electronic temperature and electric field, alone and combined, on MACE, spanning liquids, semimetals, ferroelectrics and molecules.
Automatic differentiation recovers polarizations, polarizabilities, Born effective charges and electronic heat capacities from energies and forces alone, and accurate chemical potentials when supervised with Fermi levels. 
Whereas summing single-condition models sets every cross-derivative between conditions to zero, joint DIAL models capture coupled responses, from mixed thermodynamic derivatives to hot-electron screening of an electric field.
Molecular dynamics driven by these models predicts vibrational, dielectric and ultrafast diffraction observables.
Pretrained force fields thus become extensible thermodynamic potentials, bridging ground state atomistic models and matter under experimental control.

\section*{Results}

\subsection*{One free energy of atomic positions and conditions}

\begin{figure}[htbp]
\centering
\includegraphics[width=130.7mm]{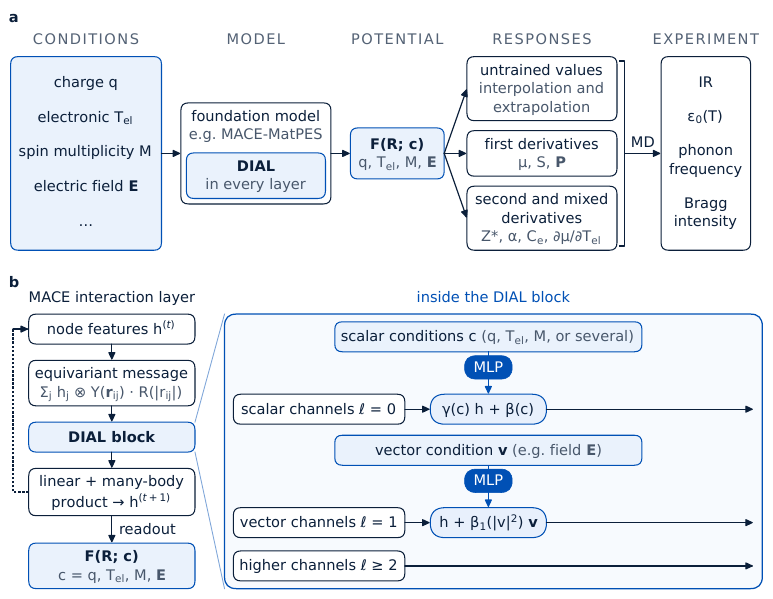}
\caption{\textbf{DIAL makes the conditions of an experiment inputs of a force field.}
\textbf{a}, Experimental conditions $c$ (added electrons $q$, electronic temperature $T_\mathrm{el}$, electric field $\mathbf{E}$, spin multiplicity $M$) enter a foundation model through a DIAL block in every interaction layer.
Fine-tuned on DFT at a few condition values, the model is one electronic free energy $F(\mathbf{R};\mathbf{c})$ whose forces drive molecular dynamics under those conditions. 
Its values at untrained conditions and its first ($\mu$, $S$, $\mathbf{P}$), second ($C_\mathrm{e}$, $\alpha$) and mixed ($Z^*$, $\partial\mu/\partial T_\mathrm{el}$) derivatives are compared with DFT and experiment.
\textbf{b}, The DIAL block inside a MACE interaction layer. Scalar conditions $s$ set $\gamma(s)$ and $\beta(s)$ through two-layer MLPs, which scale and shift the scalar ($0e$) channels. An MLP fed $|\mathbf{v}|^2$ sets $\beta_1$, which shifts the odd-parity vector ($1o$) channels along a polar vector condition $\mathbf{v}$, here the electric field $\mathbf{E}$.}\label{fig1}
\end{figure}

DIAL fine-tunes a pretrained force field on DFT at a few values of an electronic condition, with the condition entering the network as a scaled, continuous input through layers that start as the identity.
In a message-passing backbone such as MACE~\cite{batatia_mace_2023}, a DIAL block sits in every interaction layer, where it modulates the aggregated message $\mathbf{m}_i$ to each atom $i$ before the linear update (Fig.~\ref{fig1}b). 
With the imposed conditions written as $\mathbf{c}=(s,\mathbf{v})$, where $s$ collects the scalar conditions (added electrons $q$, electronic temperature $T_\mathrm{el}$, spin multiplicity $M$) and $\mathbf{v}$ is a polar vector condition such as the electric field $\mathbf{E}$, the block acts as
\begin{equation}
m^{(0e)}_{i,k}\rightarrow\gamma_k(s)\,m^{(0e)}_{i,k}+\beta_k(s),\qquad
\mathbf{m}^{(1o)}_{i,k}\rightarrow\mathbf{m}^{(1o)}_{i,k}+\beta_{1,k}\big(|\mathbf{v}|^2/v_0^2\big)\,\mathbf{v}/v_0,
\label{eq:block}
\end{equation}
where $k$ indexes the channels of the scalar ($\ell=0$, $0e$) and odd-parity vector ($\ell=1$, $1o$) irreducible representations, $v_0$ is a fixed scale of the vector condition ($E_0=1$~V/\AA{} for the field), and all other channels pass unchanged. 
Two-layer MLPs with a SiLU hidden layer set $\gamma_k=1+\gamma'_k(s)$, $\beta_k(s)$ and $\beta_{1,k}(|\mathbf{v}|^2/v_0^2)$ from invariants of the conditions, the same for every atom.
Since the coefficients are invariant and $\mathbf{v}$ shifts only channels of its own symmetry, each layer stays equivariant under joint rotations and inversions of the atoms and the field.
Scalar and vector conditions meet in the tensor products that follow the block, so a response to the field can depend on the electronic temperature. 
The last layer of each network is zero-initialized, so $\gamma'_k=\beta_k=\beta_{1,k}=0$ and fine-tuning begins at the pretrained potential for every $\mathbf{c}$, with all weights of the backbone trained together with the blocks.
The blocks add $1.5$\% to the time per molecular dynamics step on MACE-MatPES (Fig.~\ref{fig2}a, inset) and at most $4$\% on the five backbones of Fig.~\ref{fig2}d (Methods).

The training target $F(\mathbf{R};\mathbf{c})$ is the thermodynamic potential that DFT defines at fixed $\mathbf{R}$ and $\mathbf{c}$. 
In electron number and electronic temperature it is the Mermin free energy~\cite{mermin_thermal_1965}, and in a field the electric enthalpy for bulk insulators~\cite{souza_first-principles_2002, umari_ab_2002}. 
When two conditions are imposed together, both enter the same model and $F$ depends on both.
Differentiating $F$ at fixed nuclei gives the electronic and dielectric responses,
\begin{gather}
\mu=\frac{\partial F}{\partial q},\quad S=-\frac{\partial F}{\partial T_\mathrm{el}},\quad \Omega\mathbf{P}=-\frac{\partial F}{\partial\mathbf{E}},\notag \\
C_\mathrm{e}=T_\mathrm{el}\frac{\partial S}{\partial T_\mathrm{el}},\quad \alpha_{ab}=-\frac{\partial^2F}{\partial E_a\,\partial E_b},\quad Z^*_{i,ab}=-\frac{\partial^2F}{\partial R_{i,a}\,\partial E_b},
\label{eq:responses}
\end{gather}
with $\Omega$ the cell volume, $\mathbf{P}$ the polarization, $\alpha$ the polarizability and $Z^*_i$ the Born effective charge tensor of atom $i$.
No model in this work is trained on polarization, Born effective charges, polarizability or heat capacity.
Because the MLPs and the backbone are smooth, and the field enters only through $\mathbf{E}$ and $|\mathbf{E}|^2$, $F$ is smooth in every condition, including at $\mathbf{E}=0$, and its Maxwell relations hold identically.
With DIAL's scaled input and zero start, a single embedding at the input (DIAL-embed) already matches the block on charged water. 
The block in every layer also carries vector conditions and gives more accurate entropies and heat capacities (Extended Data Fig.~1), and is used throughout.

\subsection*{Reaching untrained charges, temperatures and fields}

\begin{figure}[htbp]
\centering
\includegraphics[width=130.7mm]{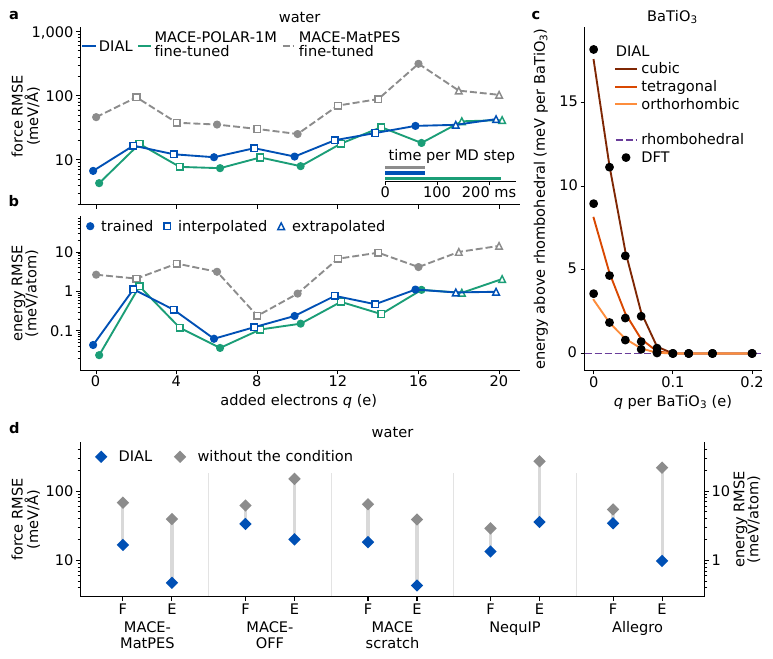}
\caption{\textbf{One model is accurate across added charge, on every backbone.}
\textbf{a},\textbf{b}, Force (\textbf{a}) and energy (\textbf{b}) RMSE of liquid water against added electrons $q$ per 324-atom cell, on independent trajectories, for models trained at $0$, $6$, $10$ and $16$e.
DIAL is on MACE-MatPES in \textbf{a}-\textbf{c}.
MACE-MatPES fine-tuned is the same backbone fine-tuned on the same data without the condition. 
MACE-POLAR-1M, about 20$\times$ larger and 3$\times$ costlier per step, carries charge from pretraining on charged molecules and is fine-tuned on the same data.
Inset: time per molecular dynamics step at $324$ atoms on one GPU, for MACE-MatPES fine-tuned, DIAL and MACE-POLAR-1M fine-tuned.
\textbf{c}, Energy of the cubic, tetragonal and orthorhombic structures of BaTiO$_3$ above the rhombohedral one against added electrons per formula unit, with the added electrons compensated by a uniform background. All four are relaxed in the cubic cell, with Ti centered or displaced along [001], [011] or [111].
\textbf{d}, Median force (left axis) and energy (right axis) RMSE over the trajectories of \textbf{a},\textbf{b}, with and without the condition, for two fine-tuned foundation models (MACE-MatPES, MACE-OFF) and three backbones trained from scratch (MACE, NequIP, Allegro).}\label{fig2}
\end{figure}

Fine-tuned at $0$, $6$, $10$ and $16$ added electrons per 324-atom cell of liquid water, DIAL on the foundation model MACE-MatPES~\cite{kaplan_foundational_2025} was tested on 11 DFT trajectories, one at each even charge up to $20$e, each started from a freshly melted box that never touched training (Fig.~\ref{fig2}a,b).
Across the trained, interpolated and extrapolated charges its errors are $7$-$43$~meV/\AA{} in force and $0.04$-$1.1$~meV per atom in energy.
The same backbone fine-tuned on the same data without the condition has $2.0$-$5.7$ times the force error and $1.9$-$20$ times the energy error at the untrained charges.
MACE-POLAR-1M~\cite{batatia_mace-polar-1_2026}, a foundation model about twenty times larger than our backbone, has $0.54$-$1.2$ times DIAL's force error after the same fine-tuning, at $2.9$ times the cost per step.
It carries charge from pretraining on the OMol25 training set with $10^8$ training frames, which includes charged molecules~\cite{levine_open_2026}.
DIAL learned charge from about six thousand DFT frames at four charges, on a foundation model pretrained only on neutral materials.

In the widely used ferroelectric BaTiO$_3$, the off-center displacement of Ti in its oxygen cage sets the polarization of the crystal, and the added electrons screen the dipole interaction that sustains it~\cite{wang_ferroelectric_2012}, so ferroelectricity weakens with electron doping~\cite{kolodiazhnyi_persistence_2010}.
Trained at densities up to $0.25$ electrons per formula unit, DIAL follows how the cubic, tetragonal and orthorhombic structures lose their energy above the rhombohedral ground state with doping ($17.6$, $8.1$ and $3.2$~meV per formula unit without doping, against $18.2$, $9.0$ and $3.6$ in DFT), to within $0.9$~meV per formula unit at every density, and finds, as DFT does, that Ti returns to the center of its cage in all of them between $0.08$ and $0.10$ electrons per formula unit (Fig.~\ref{fig2}c).

DIAL carries over to other equivariant architectures.
We added it to two foundation models, MACE-MatPES~\cite{kaplan_foundational_2025} and MACE-OFF~\cite{kovacs_mace-off_2025}, and to three architectures trained from scratch, MACE~\cite{batatia_mace_2023}, NequIP~\cite{batzner_e3-equivariant_2022} and Allegro~\cite{musaelian_learning_2023}.
Allegro has no message passing, so there the block scales and shifts the scalar features of each pair of atoms (Methods).
On every backbone, conditioning on charge lowers the median error over the water trajectories $1.6$-$4.1$-fold in force and $7.5$-$22$-fold in energy (Fig.~\ref{fig2}d).

\begin{figure}[htbp]
\centering
\includegraphics[width=130.7mm]{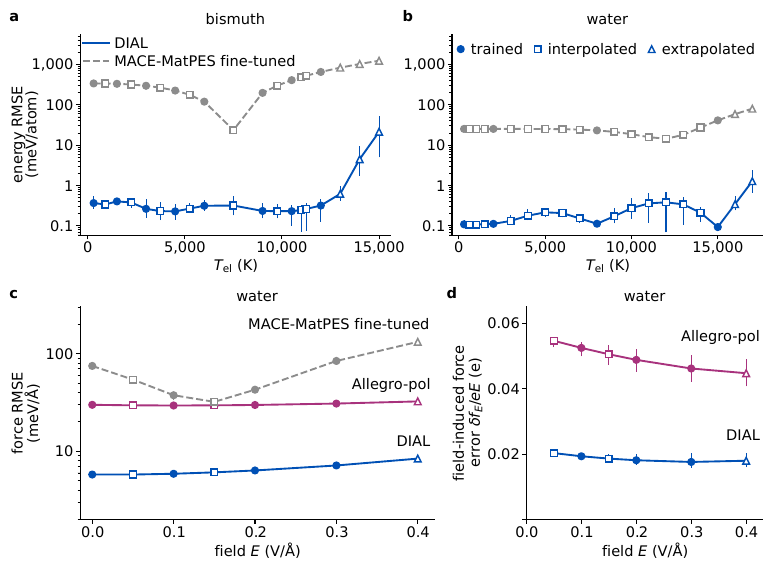}
\caption{\textbf{The same block conditions on electronic temperature and on an applied field.}
\textbf{a},\textbf{b}, Energy RMSE against electronic temperature $T_\mathrm{el}$ on held-out \textbf{a} bismuth cells and \textbf{b} water geometries. MACE-MatPES fine-tuned, without the condition, gives energy errors one and a half to three orders of magnitude higher. 
\textbf{c}, Force RMSE of water in a static field $E$ at trained, interpolated and extrapolated values on $98$ held-out geometries.
DIAL performs uniformly better than its backbone and Allegro-pol, a dedicated field model trained from scratch on the same energies and forces.
\textbf{d}, Error of the field-induced force per unit field, $[\mathbf{f}(\mathbf{E})-\mathbf{f}(0)]/|\mathbf{E}|$, on the same geometries. 
The DFT response itself is $0.48$-$0.49$~e.}\label{fig3}
\end{figure}

Electronic temperature enters through the same scalar channels as charge.
For bismuth, whose electrons a laser pulse heats to thousands of kelvin, DIAL trained at eight temperatures from $300$ to $12{,}000$~K with energy, force and entropy labels keeps the energy error at $0.23$-$0.41$ meV per atom on 11 held-out cells at 16 temperatures in that range, 8 of them untrained (Fig.~\ref{fig3}a).
The model without the condition gives each cell one energy at every temperature and is off by $24$-$649$ meV per atom.
For water trained at $300$, $2{,}000$, $8{,}000$ and $15{,}000$~K, also with entropy labels, the error is $1.3$ meV per atom at the extrapolated $17{,}000$~K and $0.09$-$0.39$ meV per atom up to $15{,}000$~K, against $14$-$41$ for the model without the condition (Fig.~\ref{fig3}b).

The electric field, a polar vector, enters through the vector channels instead.
Trained at $0$, $0.10$, $0.20$ and $0.30$~V/\AA{}, DIAL holds the force error of water in a static field at $5.8$-$8.4$ meV/\AA{} on 98 held-out geometries at trained, interpolated and extrapolated fields (Fig.~\ref{fig3}c).
Allegro-pol~\cite{falletta_unified_2025}, trained from scratch on the same energies and forces, is at $29$-$32$ meV/\AA{} at every field, while the model without the condition is at $32$-$132$ meV/\AA{}.
The field-induced part of the force, $\mathbf{f}(\mathbf{E})-\mathbf{f}(0)$ divided by $|\mathbf{E}|$, is a charge, $0.48$-$0.49$~e in DFT.
DIAL reproduces it to $0.018$-$0.020$~e and Allegro-pol to $0.045$-$0.055$~e at every field (Fig.~\ref{fig3}d).
MACE-Field~\cite{martin_general_2026}, a field coupling built for the purpose on the same foundation model, ties DIAL on forces and energies (Extended Data Fig.~2).

\newpage

\subsection*{Responses follow as derivatives}

\begin{figure}[htbp]
\centering
\includegraphics[width=130.7mm]{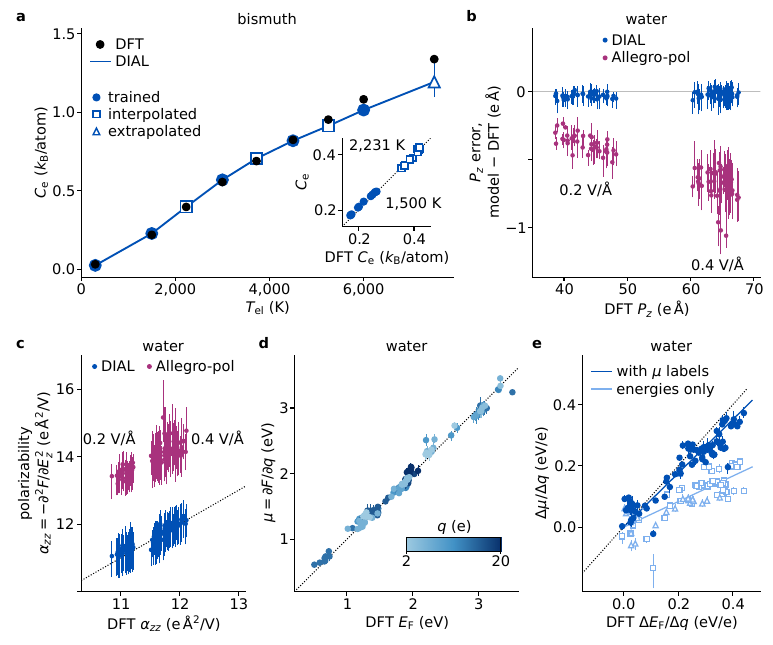}
\caption{\textbf{Responses follow as derivatives of the learned free energy.}
\textbf{a}, Electronic heat capacity $C_\mathrm{e}=-T_\mathrm{el}\,\partial^2F/\partial T_\mathrm{el}^2$ of bismuth against $T_\mathrm{el}$, averaged over 11 held-out cells, from a model trained at five temperatures up to $6{,}000$~K on energies and forces alone. 
Inset, $C_\mathrm{e}$ of each cell at $1{,}500$~K (trained) and $2{,}231$~K (untrained), model against DFT. 
\textbf{b}, Error of the cell dipole $\Omega P_z=-\partial F/\partial E_z$ on 97 held-out water geometries in a field, for DIAL and Allegro-pol, both trained on energies and forces only.
\textbf{c}, Polarizability $\alpha_{zz}=-\partial^2F/\partial E_z^2$ against DFT on the same geometries, which come from molecular dynamics at $0.2$ and $0.4$~V/\AA{}.
\textbf{d}, Chemical potential $\mu=\partial F/\partial q$ of water against the DFT Fermi level on 62 geometries whose Fermi levels were held out, for a model trained at every charge from $2$ to $20$e with Fermi levels as labels (mean absolute error $68$ meV).
\textbf{e}, Change of $\mu$ between adjacent charges against DFT. 
The summed model secants are $0.88$ of the summed DFT secants with $\mu$ labels and $0.42$ from energies alone.}\label{fig4}
\end{figure}

As the conditions are real-valued inputs to a smooth network, $F$ can be differentiated with respect to them as readily as with respect to the atomic positions, and each response of equation~(\ref{eq:responses}) comes from the trained model itself.
The electronic heat capacity $C_\mathrm{e}=-T_\mathrm{el}\,\partial^2F/\partial T_\mathrm{el}^2$ sets how hot the electrons of a laser-excited solid become.
For bismuth it comes from a model trained at five temperatures up to $6{,}000$~K on energies and forces alone.
Averaged over 11 held-out cells, it differs from DFT by 2.8\% on average between $1{,}500$ and $6{,}000$~K  (Fig.~\ref{fig4}a). 
A fit $E(\mathbf{R})+g(T_\mathrm{el})$, whose electronic term ignores the geometry, matches this average too, so the test is how $C_\mathrm{e}$ differs between cells.
At $1{,}500$~K the cells span $0.17$-$0.27$~$k_\mathrm{B}$ per atom, and the model places each to $0.004$-$0.014$~$k_\mathrm{B}$ per atom, at this trained temperature and at the untrained $2{,}231$~K, against $0.024$-$0.036$ when every cell is given the mean of the test cells (Fig.~\ref{fig4}a, inset).

In a field, the cell dipole $\Omega P_z=-\partial F/\partial E_z$ and the polarizability $\alpha_{zz}=-\partial^2F/\partial E_z^2$ are the first and second derivatives. 
On 97 held-out water geometries the dipole has an RMSE of $0.03$-$0.11$~e\AA{} (Fig.~\ref{fig4}b).
Allegro-pol, trained on the same energies and forces, is off by $-0.44$ to $-0.68$~e\AA{} on average, by an amount that differs between its models (Extended Data Fig.~2). 
DIAL's models are within 5\% of the DFT mean of $\alpha_{zz}$ ($11.6$ against $11.5$~e\AA$^2$/V overall), while Allegro-pol's are 16-25\% high (Fig.~\ref{fig4}c).

For added charge, the response is the chemical potential $\mu=\partial F/\partial q$, the energy to add one more electron. 
From energies alone at four charges, the model's $\mu$ is off by $209$ meV, and its rise per added electron, $\Delta\mu/\Delta q$, is $0.42$ of the DFT slope (Fig.~\ref{fig4}e). 
Because $\mu$ is a derivative of the same $F$, the Fermi level that every DFT calculation reports can serve as its label at no extra cost. 
Trained with it at every charge from 2 to 20e, the model reproduces $\mu$ to $68$ meV on 62 geometries whose Fermi levels were held out, against $109$ meV for the mean training Fermi level of each charge and cell (Fig.~\ref{fig4}d), and $\Delta\mu/\Delta q$ reaches $0.88$ of DFT (Fig.~\ref{fig4}e).

\subsection*{Mixed derivatives give coupled responses}
  
\begin{figure}[htbp]
\centering
\includegraphics[width=130.7mm]{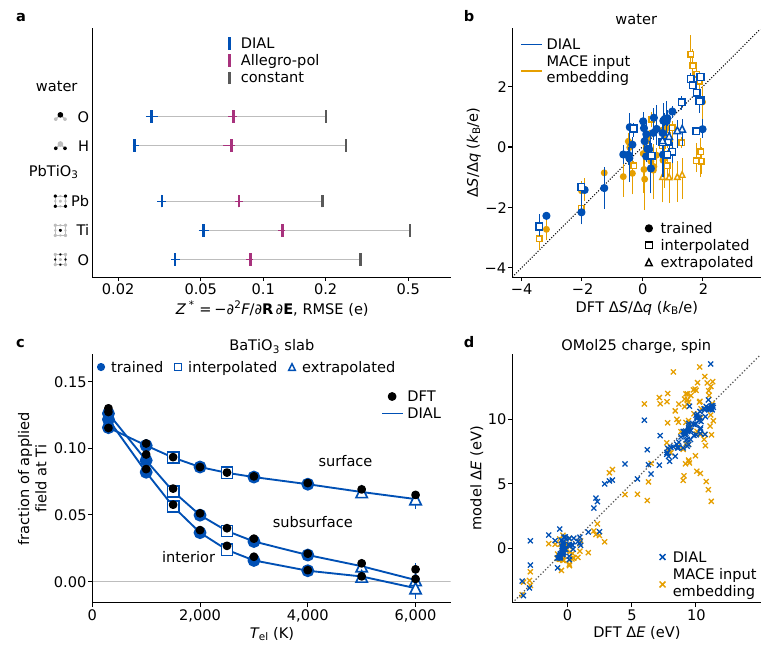}
\caption{\textbf{Mixed derivatives across conditions.}
\textbf{a}, Born effective charge $Z^*=-\partial^2F/\partial\mathbf{R}\,\partial\mathbf{E}$, RMSE per element on held-out water and PbTiO$_3$ geometries, for DIAL and Allegro-pol, both trained on energies and forces only, and for one constant charge per element.
\textbf{b}, Entropy change per added electron between adjacent charges, $\Delta S/\Delta q$, against DFT on held-out water geometries, for one joint model of charge and electronic temperature trained with entropy labels, built with DIAL or with MACE's built-in input embedding. 
A sum of single-condition models gives zero.
\textbf{c}, Fraction of an applied field reaching surface, subsurface and interior Ti in BaTiO$_3$ slabs against $T_\mathrm{el}$, from one joint model of field and electronic temperature.
The field at each Ti is the change of its force with the applied field divided by the bulk Ti Born charge.
A sum of a field-only and a temperature-only model would keep the field-only model's value at every $T_\mathrm{el}$.
\textbf{d}, Vertical ionization energy of OMol25 molecules held out from training, model against DFT for DIAL conditioned on charge and spin multiplicity, and for MACE's built-in input embedding of both (mean absolute errors $0.68$ and $1.57$~eV respectively).}\label{fig5}
\end{figure}

Every input of $F$ couples to every other through its mixed derivatives. 
The most familiar is the Born effective charge $Z^*_i=-\partial^2F/\partial\mathbf{R}_i\partial\mathbf{E}$, the force that a field exerts on atom $i$ per unit field.
The field models give it within $0.02$-$0.05$~e for every element of held-out water and PbTiO$_3$ geometries, two to three times closer to DFT than Allegro-pol trained on the same energies and forces and six to ten times closer than a fixed charge per element (Fig.~\ref{fig5}a).

Conditions rarely act one at a time. 
A laser pulse heats the electrons of a material that may also be charged or under a field, and a molecule that loses an electron also changes its spin. 
The response to one condition then depends on the others through mixed derivatives of $F$ such as $\partial^2F/\partial q\,\partial T_\mathrm{el}$, which models built for one condition each cannot supply: in a sum $F_1(\mathbf{R};c_1)+F_2(\mathbf{R};c_2)$ every mixed derivative vanishes. 
In water this derivative is the entropy each added electron carries, $\partial S/\partial q$, which by the Maxwell relation $\partial S/\partial q=-\partial\mu/\partial T_\mathrm{el}$ is also how fast the Fermi level falls as the electrons heat.
DFT gives it between $-3.4$ and $+2.0$~$k_\mathrm{B}$ per electron, depending on the charge and the geometry.
One DIAL model of charge and electronic temperature, trained with entropy labels at each charge, follows it on held-out geometries with Pearson $r=0.80$-$0.85$ over 48 charge steps (Fig.~\ref{fig5}b), and its energies are $2$-$10$ times closer to DFT than those of the two single-condition models added together.
MACE's built-in input embedding, which feeds the raw $q$ and $T_\mathrm{el}$ to the network from a random start, captures 12\% of the DFT variation against DIAL's 45\%.

Heating the electrons also changes how a material responds to a field.
In a BaTiO$_3$ slab, carriers excited across the gap screen an applied field, so the field that reaches each Ti atom falls as the electrons heat, whereas a field model and a temperature model added together would keep it at the field-only model's value at every temperature.
Because the field is applied as a potential across the vacuum, the field at each Ti is itself a prediction of the model (Methods).
In one DIAL model of both conditions, the field and the temperature enter separate channels of the block and meet in the tensor products that follow.
On held-out slabs, the fraction of the applied field at interior Ti falls $15.0$-fold from 300 to 4,000~K, against $14.9$-fold in DFT ($13.7$ against $12.8$-fold on eight slabs from independent runs; Supplementary Note~5), while surface Ti keeps more than half of its field, as in DFT (Fig.~\ref{fig5}c).
  
On public molecular data, where charge and spin change together, conditioning on both at once with DIAL outperforms both MACE's own embedding of the two and a sum of single-condition models. 
Removing an electron from a closed-shell molecule leaves a doublet, so the energy this costs depends on charge and spin multiplicity at once.
On the OMol25 dataset~\cite{levine_open_2026}, one DIAL model of both, fine-tuned from MACE-OFF~\cite{kovacs_mace-off_2025}, predicts this vertical ionization energy for molecules it never saw to $0.68$~eV over 134 held-out charge steps (Fig.~\ref{fig5}d). 
On the same backbone and data, MACE's built-in embedding of charge and multiplicity reaches $1.57$~eV and DIAL conditioned on charge alone $2.11$~eV.
A charge-only and a spin-only model added together carry $1.8$ times the energy error per state of the joint model, because neither sees how the spin that a molecule adopts at each charge changes its energy.

\newpage

\subsection*{Simulating experiments from learned responses}

\begin{figure}[htbp]
\centering
\includegraphics[width=130.7mm]{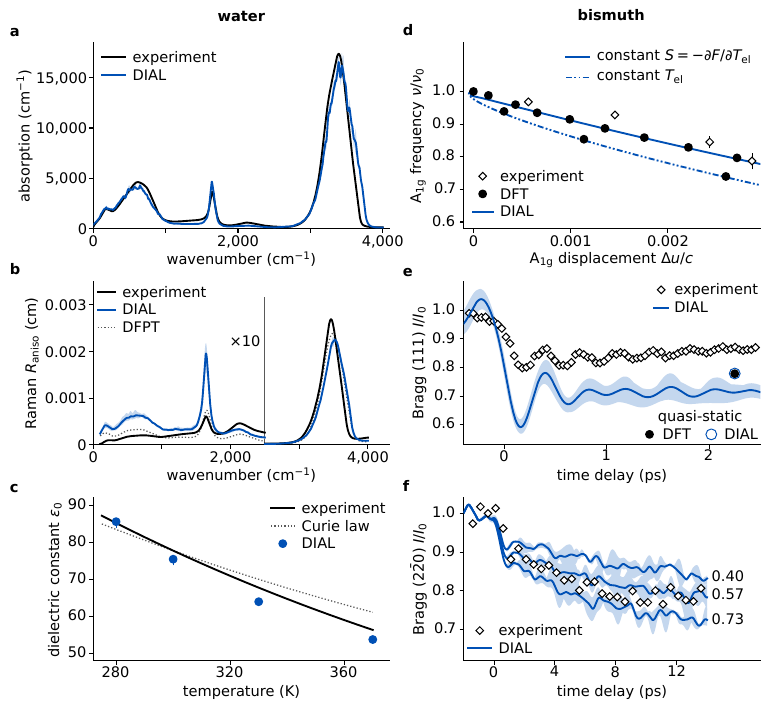}
\caption{\textbf{Experiments simulated from the learned responses.}
\textbf{a}, Infrared absorption of water at 300~K from the learned Born charges, with the harmonic quantum correction.
The intensities of the four main bands are within 8\% of experiment~\cite{bertie_infrared_1996}.
\textbf{b}, Anisotropic Raman spectrum of water from the learned polarizability, compared with experiment and a density functional perturbation theory (DFPT) simulation~\cite{morawietz_interplay_2018}.
The stretch band agrees with both references, while the low-frequency bands are too intense.
\textbf{c}, Static dielectric constant of water from fluctuations of the cell dipole at the measured density for each temperature, against experiment~\cite{fernandez_formulation_1997}.
\textbf{d}, A$_{1g}$ frequency of bismuth against the A$_{1g}$ displacement set by the excitation, along paths at constant electronic entropy and constant electronic temperature, for DFT and DIAL, against experiment~\cite{fritz_ultrafast_2007}.
\textbf{e}, (111) Bragg intensity after the pump from molecular dynamics at constant electronic entropy without electron-phonon coupling (128 atoms) against experiment~\cite{fritz_ultrafast_2007} at $1.2$~mJ~cm$^{-2}$. 
The simulation reproduces the coherent A$_{1g}$ oscillation, about $15\%$ slow, and drops deeper than measured. 
At the excited equilibrium DIAL equals DFT.
\textbf{f}, (2$\bar{2}$0) Bragg intensity~\cite{sciaini_electronic_2009} from two-temperature molecular dynamics (1,024 atoms).
Electron-phonon coupling from ref.~\cite{arnaud_electron_2013} at three fractions of the pump energy absorbed (labels).}\label{fig6}
\end{figure}

The comparisons so far have been with DFT on held-out geometries. 
A measurement averages a response over the configurations that a system visits under its own conditions, so it tests the learned free energy along trajectories the model generates itself, and the DFT it was trained on along with it.
In liquid water, the infrared absorption is set by how the charges of the molecules shift as they vibrate and turn, the Born effective charges of Fig.~\ref{fig5}a.
The water field model, trained on energies and forces at $0$-$0.30$~V/\AA{}, gives them at every step of zero-field molecular dynamics as derivatives of $F$ at $\mathbf{E}=0$, together with the dipole and the polarizability.
On frames sampled from these trajectories, they differ from DFT by less than half their held-out error (Methods).
The infrared intensities of the four main bands are within 8\% of experiment~\cite{bertie_infrared_1996} (Fig.~\ref{fig6}a), whereas one constant charge per element misses the stretch and bend intensities by factors of two and three, respectively (Supplementary Fig.~\ref{sfig:ir}).
Previous approaches used separately trained dipole networks, latent charges or potentials trained in a field~\cite{krishnamoorthy_dielectric_2021, joll_machine_2024, zhong_machine_2025, zhang_universal_2023}.

The anisotropic Raman spectrum from the polarizability matches both experiment and a density functional perturbation theory (DFPT) simulation with the same functional~\cite{morawietz_interplay_2018} in the stretch band, while the bands below 2,000~cm$^{-1}$ are $2.1$-$4.8$ times too intense (Fig.~\ref{fig6}b).
These bands reflect small changes in polarizability with bending and intermolecular motion, whose signature in the training forces is comparable to the model's force error.
The static dielectric constant from fluctuations of the cell dipole is $75.4$ at 300~K, compared with $77.7$ measured~\cite{fernandez_formulation_1997}, and lies within 6\% of experiment from 280 to 370~K. 
Its relative temperature slope is $(-5.14\pm0.22)\times10^{-3}$~K$^{-1}$, compared with $-4.59\times10^{-3}$~K$^{-1}$ measured and $-3.46\times10^{-3}$~K$^{-1}$ for a Curie law with fixed dipole correlations (Fig.~\ref{fig6}c).

In bismuth, electrons heated by a femtosecond pulse to thousands of kelvin displace the atoms along the A$_{1g}$ mode and soften it~\cite{fritz_ultrafast_2007}.
If the electrons remain thermalized and exchange no heat with the lattice over an oscillation period, their entropy $S=-\partial F/\partial T_\mathrm{el}$ stays fixed while $T_\mathrm{el}$ adjusts as the atoms move.
Tracing this path requires both $F$ and $S$ along the motion. The DIAL model, trained with entropy labels, provides both.
DIAL reproduces DFT along the constant-entropy and fixed-$T_\mathrm{el}$ paths, and the measured frequencies lie closer to the constant-entropy path (Fig.~\ref{fig6}d).
Molecular dynamics at constant electronic entropy captures the displacive onset of the (111) Bragg intensity and reproduces the frequency of the coherent A$_{1g}$ oscillation to 15\%.
DIAL and DFT give nearly identical quasi-static intensities at $1.2$~mJ~cm$^{-2}$ ($0.779$ and $0.778$, respectively). In the simulation, atomic motion lowers the intensity to $0.71$, compared with $0.835$ measured (Fig.~\ref{fig6}e).
Coupled to a two-temperature model with first-principles electron-phonon coupling~\cite{arnaud_electron_2013}, the same model simulates 1,024 atoms over the 14~ps of the electron-diffraction experiment. The measured drop in the (2$\bar{2}$0) Bragg intensity~\cite{sciaini_electronic_2009} at 10~ps lies between the runs with absorbed fractions of $0.57$ and $0.73$ of the pump energy (Fig.~\ref{fig6}f).

\newpage

\section*{Discussion}

A force field is usually a potential energy surface, a map from atomic positions to an energy for a material in its ground state.
DIAL makes it a thermodynamic potential.
The conditions that an experiment imposes enter as inputs beside the positions, and the model learns the free energy that DFT defines under them.
Much of what is otherwise built model by model then comes from this one function.
Evaluated between and beyond its training values, it describes the material at conditions for which no calculation was run.
Differentiated with respect to a condition, it gives the response that an experiment measures, and here polarization, Born effective charges, polarizability and heat capacity needed neither models nor labels of their own.
Differentiated with respect to two conditions, it gives the coupling between them, which is zero by construction when each condition has its own model.
One joint model gave the entropy that an added electron carries in water, and another the screening of an applied field by hot carriers in BaTiO$_3$.

Little is needed to get there.
Fine-tuning at a few values of a condition was enough in every system, on 180 DFT frames at five electronic temperatures for bismuth and on about six thousand at four charges for water.
From those four charges the water model is accurate from the neutral liquid to excess electron plasma densities, at charges it never saw.
With a tenth of the water frames the model's force error at untrained charges is less than half, and its energy error less than a fifth, of that of the model without the condition trained on all of them (Extended Data Fig.~3).
The same block handles scalar and vector conditions, one condition or two together, on five equivariant backbones including three different architectures.
It can equally be added to a larger backbone or to one already pretrained for specific applications, to supply the conditions that backbone lacks.

Driven by such a model, molecular dynamics takes the conditions of an experiment as inputs and returns the quantities the experiment measures.
A water model trained on energies and forces in a field, without polarization labels, gives the infrared intensities of the liquid within 8\% and its dielectric constant within 6\% of measurement.
A bismuth model supplies the electronic entropy along the motion of the atoms, and with it the constant-entropy path to which the measured phonon softening lies closest.
The scope of the approach follows from what $F$ is.
It is the free energy of electrons in equilibrium at fixed nuclei, under conditions uniform over the cell, and it is no more accurate than the DFT that trains it.
It contains no rates, and the exchange of energy between electrons and lattice came from a two-temperature model.
A response without labels is learned through its trace in the energies and forces, and is missed where that trace is weaker than the model's error.

A condition that is an input can change during a simulation.
It can follow the course of an experiment in time, as the electronic temperature already does in the two-temperature simulations of bismuth.
Set atom by atom, a condition could also vary in space wherever it changes slowly on the scale of the model's range, as when a pulse heats the surface of a film or a field falls across one layer of a device.
Further conditions, such as an electrode potential or the density of photoexcited carriers, could act as inputs in the same way, alone or together, with their couplings following as mixed derivatives.
Since the model is differentiable in its conditions, a condition that an experiment does not measure, such as the energy a sample absorbs from a pump pulse, could be inferred from the response that it does measure.
DFT codes take these conditions as inputs and return Fermi levels and entropies with every calculation, so the datasets behind today's foundation models, recomputed at a few condition values, could pretrain a foundation thermodynamic potential, a single free energy of atoms and conditions across chemistry.
With DIAL, a force field simulates a material under the conditions of its use and processing.
This links scientific foundation models and laboratory experiments as artificial intelligence moves into the physical sciences.

\newpage

\section*{Methods}

\subsection*{The DIAL block}

A DIAL block acts on the features of one interaction layer as in equation~(\ref{eq:block}).
In a message passing backbone, such as MACE or NequIP, every interaction layer has its own block.
Two MLPs, each with one hidden layer of width 128 and SiLU activation, map the scalar conditions $s$ to $\gamma'_k(s)$ and $\beta_k(s)$ for every scalar channel $k$.
Two scalar conditions enter the same MLPs as one two-component input, and the block itself can couple them.
For the electric field, an MLP of hidden width 64 maps $|\mathbf{E}|^2/E_0^2$, with $E_0=1$~V/\AA{}, to coefficients $\beta_{1,k}$, and the vector term $\beta_{1,k}(|\mathbf{E}|^2/E_0^2)\,\mathbf{E}/E_0$ is added to the first 128 odd-parity vector channels of the message.
Because this term depends on the field only through $\mathbf{E}$ and $|\mathbf{E}|^2$, $F$ and its field derivatives are analytic at $\mathbf{E}=0$.
The last layer of every MLP is initialized to zero, so every block starts as the identity and training starts from the pretrained potential at every condition.

The added electrons enter as $q/N$, with $N$ the number of atoms, the electronic temperature as $k_\mathrm{B}T_\mathrm{el}$ in eV and the spin multiplicity as the number of unpaired electrons per atom.
Therefore one input value describes the same state in cells of different size, e.g. a model trained at up to 16 added electrons per 324 atoms covers up to 0.05 electrons per atom.

In MACE~\cite{batatia_mace_2023} the block acts in every interaction layer on the aggregated message before the linear update.
In NequIP~\cite{batzner_e3-equivariant_2022} it acts on the scalar node features output by each layer, and in Allegro~\cite{musaelian_learning_2023}, which has no message passing, once on the scalar pair features.
The DIAL blocks add $100{,}096$ parameters to the $655{,}534$ of the water model, which is $1.1$\% of the $9.06$~M parameters of the MACE-MatPES checkpoint.

\subsection*{Free energies and labels}
Each model is trained on the free energy that DFT defines at fixed nuclei for the imposed conditions, and on its forces, so that its derivatives in the conditions are thermodynamic responses.
Added electrons sit in a periodic cell with a uniform compensating background.
Kohn-Sham levels, and with them $\mu=\partial F/\partial q$, are then measured from the average electrostatic potential of the cell, whose offset from vacuum depends on the charge and the cell.
Each $\mu$ is therefore compared with the DFT Fermi level of the same geometry in the same cell, which equals $\partial F/\partial q$ in this convention.
For charged water the energy label is the energy extrapolated to zero smearing and the forces and Fermi levels belong to the smearing free energy.
The two energies differ by at most $0.2$~meV per atom.
At a finite electronic temperature the occupations follow the Fermi-Dirac distribution and the label is the Mermin free energy $F=U-T_\mathrm{el}S$~\cite{mermin_thermal_1965}.

For a field in a bulk insulator the label is the electric enthalpy $F=E_\mathrm{KS}-\mathbf{M}\cdot\mathbf{E}$, with $\mathbf{M}=\Omega\mathbf{P}$ the Berry-phase cell dipole~\cite{king-smith_theory_1993,souza_first-principles_2002,umari_ab_2002}, defined up to a quantum $eL$ per axis for a cell edge $L$.
Each geometry takes at zero field the branch nearest a reference dipole, which keeps $\mathbf{M}$ continuous between geometries, and at each field the branch nearest $\mathbf{M}(0)+\alpha\mathbf{E}$.
A field $E$ in the periodic water cell raises the potential by $eEL$ across it ($L=14.8$~\AA{}), which is $4.4$~eV at $0.30$~V/\AA{}, below the Kohn-Sham gap of the labels ($6.4$-$7.3$~eV).
In the slabs the field is a sawtooth potential $-Ez$ whose jump lies in the vacuum, with a dipole correction, so $E$ is the field in the vacuum.
The slab labels are Mermin free energies ($E-T_{\mathrm{el}}S$) in that potential.
Fermi levels are labels in the water model of Fig.~\ref{fig4}d,e and the doped BaTiO$_3$ models.
Entropies are labels in the water temperature model, the joint water model and the bismuth models of Figs~\ref{fig3}a and~\ref{fig6}d-f.
No model is trained on $\mathbf{P}$, $Z^*$, $\alpha$ or $C_\mathrm{e}$.

\subsection*{Data sets}

Supplementary Table~\ref{stab:data} lists the training, validation and test frames of every data set.

\emph{Water with added electrons (Figs~\ref{fig2}a,b,d and~\ref{fig4}d,e).} 
Liquid water, 108 molecules in cubic cells of 13.8 and 14.8~\AA{} ($1.23$ and $1.00$~g~cm$^{-3}$), was sampled by ab initio molecular dynamics at 300~K with 0, 6, 10 and 16 added electrons (16 only in the larger cell), using VASP~\cite{kresse_efficient_1996} and r$^2$SCAN~\cite{furness_accurate_2020}. The four trajectories give $6{,}423$ frames ($1{,}455$ at 0e, $2{,}000$ at 6e and at 10e, and $968$ at 16e), the training set of the preprint of an earlier version of this work~\cite{sahel-schackis_equifilm_2026}.
The test set of Fig.~\ref{fig2}a,b,d is 11 DFT trajectories at 300~K, one at each even charge from 0 to 20e in the 14.8~\AA{} cell. Each starts from its own box melted with a classical water model and is equilibrated at its charge, and its 60 scored frames lie at least 1.40~\AA{} from every training geometry. The medians of Fig.~\ref{fig2}d are over these 11 trajectories.
The 62 geometries of Fig.~\ref{fig4}d,e are training frames recomputed at 2-20e, so the test holds out their Fermi levels and their energies and forces at the other charges.

\emph{Water at electronic temperature (Fig.~\ref{fig3}b).} 
The same settings with Fermi-Dirac occupations give training frames at 300, 2,000, 8,000 and 15,000~K, with entropies as labels on every frame.
The 24 test geometries come from trajectories that supplied no training frame, at least $0.42$~\AA{} from training, and are computed at 21 temperatures from 300 to 20,000~K, 17 of them untrained.
Below about $5{,}500$~K, heating the electrons changes the forces by less than DIAL's error on that change (Supplementary Fig.~\ref{sfig:learn}).

\emph{Water in a field (Figs~\ref{fig3}c,d, \ref{fig4}b,c, \ref{fig5}a and~\ref{fig6}a-c).}
Water in the 14.8~\AA{} cell, sampled by molecular dynamics at each field, was labeled with CP2K~\cite{kuhne_cp2k_2020}, revPBE-D3~\cite{zhang_comment_1998,grimme_consistent_2010} and fixed occupations at $E_z=0$, $0.10$, $0.20$ and $0.30$~V/\AA{}.
Of the 98 test geometries, 38 come from an MD run in a field of $0.20$~V/\AA{} along $(1,2,3)/\sqrt{14}$ which supplied no training geometry.
The other 60 come from $2.2$-$7.0$~ps of a run at $0.40$~V/\AA{} whose frames between $1.0$ and $2.1$~ps supplied 10 training geometries.
Each test geometry is labeled at eight field settings: the four training fields along $z$ ($0$, $0.10$, $0.20$ and $0.30$~V/\AA{}), $0.05$ and $0.15$~V/\AA{} between them, $0.40$~V/\AA{} beyond them, and $0.20$~V/\AA{} along $(1,2,3)/\sqrt{14}$, a direction absent from training.

\emph{Joint charge and electronic temperature in water (Fig.~\ref{fig5}b).}
A grid of 0, 6, 10 and 16e at 300, 2,000, 8,000 and 15,000~K was computed at fixed geometry in the 13.8~\AA{} cell with three combinations held out.
The training set adds cells at 0 and 2e on eight more geometries and frames of the neutral and charged trajectories, with entropies as labels on every frame with Fermi-Dirac occupations.
The four test geometries are frames of the charged-water runs $0.23$-$0.84$~\AA{} from the nearest training geometry.

\emph{Bismuth (Figs~\ref{fig3}a, \ref{fig4}a and~\ref{fig6}d-f).} 
Cells of 16 atoms at the room temperature lattice with random displacements were labeled with Quantum ESPRESSO~\cite{giannozzi_quantum_2009}, LDA with spin-orbit coupling and Fermi-Dirac occupations.
The 11 test cells, eight new random displacement cells made like the 36 training cells and three undisplaced cells, lie $0.06$-$0.20$~\AA{} from the nearest training cell.
The models of Fig.~\ref{fig3}a are trained at eight temperatures from 300 to 12,000~K, and those of Figs~\ref{fig4}a and~\ref{fig6}d-f at 300, 1,500, 3,000, 4,500 and 6,000~K; those of Fig.~\ref{fig4}a have no entropy labels.

\emph{BaTiO$_3$ with added electrons (Fig.~\ref{fig2}c).} 
Fixed cells of 5 and 40 atoms were labeled with Quantum ESPRESSO and PBEsol~\cite{perdew_restoring_2008} at 0, 0.025, 0.05, 0.075, 0.10, 0.13, 0.17 and 0.25 added electrons per formula unit.
With a uniform compensating background, each added electron raises the DFT total energy by about the Fermi level, $11.5$-$14.1$~eV here, an offset set by the code's zero of potential. 
We subtract $12$~eV per added electron from every energy label, as if the electrons came from a reservoir at $12$~eV, close to the mean Fermi levels of the doped cells ($12.4$-$13.1$~eV).
This changes no force and no energy difference between geometries at the same charge.
The Fermi-level labels, $\partial E/\partial q$, shift by the same $12$~eV.
Test geometries come from separate molecular dynamics runs and patterns of another random seed, at least 0.06~\AA{} from training, and Fig.~\ref{fig2}c compares relaxations by the model with DFT relaxations at the same settings, none of them in a training or test set.

\emph{BaTiO$_3$ slabs (Fig.~\ref{fig5}c).} 
Slabs of 207 atoms from four molecular dynamics runs and from constructed polar patterns were labeled with CP2K, PBEsol and Fermi-Dirac occupations, in training at vacuum fields up to $\pm0.10$~V/\AA{} and $T_\mathrm{el}$ of $300$-$4{,}000$~K.
The six test slabs are the last snapshots of the four runs, $1.5$-$2.0$~ps after their last training snapshot, and two constructed polar slabs; all six are labeled also at $\pm0.15$~V/\AA{} and at 5,000-6,000~K.
Of the four slabs from the runs, Fig.~\ref{fig5}c averages the three whose interior Ti responds in DFT with $\delta f_{\mathrm{Ti},z}/\delta E_\mathrm{vac}>0.3$~e at 300~K.
Twelve slabs from further molecular dynamics runs, which supplied no training frame, are compared in Supplementary Fig.~\ref{sfig:slabs}.

\emph{PbTiO$_3$ (Fig.~\ref{fig5}a).} 
Cells of 135 atoms along the path from tetragonal to cubic and of 270 atoms with domain walls were labeled with CP2K, LDA and fixed occupations at Berry-phase fields of 0 and $\pm0.025$~V/\AA{} along two axes, and on a third of the training geometries also at $\pm0.05$~V/\AA{} along $z$.
The 63 test geometries come from later windows of the training runs, runs with other seeds, unseen points of the path and domain-wall cells, and their Born charges are read at a trained field step.

\emph{OMol25 (Fig.~\ref{fig5}d).} 
Molecules of the electrolyte domain of OMol25~\cite{levine_open_2026} ($\omega$B97M-V/def2-TZVPD~\cite{mardirossian__2016}) were split by formula, so no test formula is in the fine-tuning data.
The test is the energy to remove one electron at fixed geometry, between a singlet and a doublet, on 134 charge steps of 112 formulas.
The model takes the molecular charge, which counts electrons removed and is opposite in sign to $q$.
The comparison of the joint model with single-condition models uses a second OMol25 set of 8,991 training frames, tested on 2,118 states that form 1,059 spin ladders at fixed charge.

\subsection*{Training}

DIAL models are fine-tuned from MACE-MatPES~\cite{batatia_foundation_2025,kaplan_foundational_2025} (r$^2$SCAN checkpoint, cutoff 6.0~\AA{}).
The OMol25 models and the MACE-OFF arm of Fig.~\ref{fig2}d, an arm being the models of one configuration, start from MACE-OFF (the MACE-OFF23 medium model) \cite{kovacs_mace-off_2025}, and the MACE, NequIP and Allegro arms of Fig.~\ref{fig2}d are trained from scratch, the MACE one with MACE's default interaction blocks.
Every model on a MACE backbone is trained with one recipe, set without a systematic hyperparameter search (departures in Supplementary Table~\ref{stab:train}).
Every weight of the backbone trains with the blocks, using Adam with AMSGrad on batches of two frames for 250 epochs.
The loss, the mean squared error of the energy per atom with weight 1 plus that of the force components with weight 100, is minimized at a learning rate of 0.01 for 150 epochs and then at 0.001 with energy weight 1,000.
A Fermi-level or entropy label adds the weighted squared difference between the label and the derivative of the energy with respect to the matching condition input.
The released weights are the exponential moving average (decay 0.99) at the second-stage epoch of lowest loss on the validation frames, about a tenth of the training data.
The water models trained with Fermi levels continue the charged water models of the same seed for 21 epochs on energies at every charge from 0 to 20e with Fermi-level labels, and a matched arm trained the same way without the labels isolates their effect.
Every arm has three models from different seeds unless stated otherwise; the MACE-OFF23 and NequIP arms of Fig.~\ref{fig2}d and the OMol25 DIAL model of charge have one.
Training runs in double precision except for NequIP, Allegro, MACE-POLAR-1M and Allegro-pol, and all molecular dynamics runs in double precision.
On MACE-MatPES the receptive field is 12~\AA{}.

\subsection*{Baselines and ablations}

Every trained comparison model learns from the data of the DIAL model it is compared with.
The model without the condition is the same backbone and recipe with no condition input.
MACE's built-in input embedding passes the raw condition values through a small, randomly initialized network into the initial node features, so training does not start from the pretrained model.
DIAL-embed is the minimal form of DIAL: MACE's input embedding with DIAL's scaled inputs and a zero-initialized output, about 2,400 parameters, entering once on the initial node features.
An embedding of scalars cannot carry a vector condition.
The reduced forms keep only the scale or only the shift, both at hidden width 64, or the full block in one interaction layer, and the frozen-backbone arm trains the blocks alone.
A sum of single-condition models adds DIAL models trained on one condition each and subtracts the energy they share, so that every mixed derivative vanishes.
For the slabs both are trained on the data of the joint model and the model without the condition is subtracted, so their sum has the field response of the field-only model at every $T_\mathrm{el}$.
For joint water they are trained on its cells at 0e or at 300~K.
For OMol25, charge-only and spin-only models are trained on the second set and the model without the condition is subtracted.

Geometry-blind baselines let the condition act only through a term that ignores the geometry.
For energies, a per-atom offset fitted at each trained condition is added to the model without the condition (Supplementary Fig.~\ref{sfig:offset} for water at electronic temperature).
For the chemical potential of Fig.~\ref{fig4}d, the baseline is the mean DFT Fermi level of the training frames at each charge in each cell.
For the heat capacity of Fig.~\ref{fig4}a, a spline through the mean training free energies gives the average curve, and the per-cell comparison uses the mean DFT heat capacity of the test cells, the best value any geometry-blind model can reach.

MACE-POLAR-1M~\cite{batatia_mace-polar-1_2026}, a model of 15 million parameters (DIAL's charged-water model has 0.8 million) with long-range electrostatics, is fine-tuned on the charged-water frames with its own charge input and recipe (Supplementary Table~\ref{stab:train}), as one model.
MACE-Field~\cite{martin_general_2026} is fine-tuned from MACE-MatPES on the field data with DIAL's recipe and on energies and forces only and differs from DIAL in the field coupling alone.
Allegro-pol~\cite{falletta_unified_2025}, with the field entering its input embedding, is trained from scratch on the same energies and forces, without the polarization, Born-charge and polarizability labels it can also take, so that both models learn the responses from the same labels.
Allegro-pol has 0.24 million parameters, its own recipe and no pretraining.
The constant-charge comparator gives each water element the mean of its DFT Born charge $Z^*_{zz}$ over the 98 test geometries, $q_\mathrm{H}=0.52$~e and $q_\mathrm{O}=-2q_\mathrm{H}$, and each PbTiO$_3$ lattice site its mean training tensor; the infrared control uses these charges along DIAL's trajectories.

\subsection*{Responses}

Field responses and the entropy per added electron are read in the same way from the model and from DFT; $\mu$ and $S$ are compared with the DFT Fermi level and entropy.
The Born charges of water in Fig.~\ref{fig5}a are secants of the forces, $Z^*_{i,bz}=[f_{ib}(E_z)-f_{ib}(0)]/E_z$ at $E_z=0.10$~V/\AA{}, for DIAL, Allegro-pol and DFT, and the $zz$ component is scored.
DIAL's secants differ from its exact zero-field derivative by about $0.01$~e r.m.s.
Those of PbTiO$_3$ are central differences at $\pm0.025$~V/\AA{}, scored on the diagonal components along the two field axes.
The cell dipole and polarizability of Fig.~\ref{fig4}b,c come from a fit of $F(E)-F(0)=-M_zE-\alpha_{zz}E^2/2$ to the energies at $0$-$0.20$~V/\AA{} of the 97 test geometries.
The model's chemical potential and heat capacity $C_\mathrm{e}=T_\mathrm{el}\,\partial S/\partial T_\mathrm{el}$ are central differences of its energy and entropy, and the DFT heat capacity is the finite difference of the DFT entropy over each cell's temperatures.
The entropy per added electron of Fig.~\ref{fig5}b is the secant $\Delta S/\Delta q$ between adjacent charges at fixed geometry and $T_\mathrm{el}$.
The slope of Fig.~\ref{fig4}e is the sum of the model's secants $\Delta\mu/\Delta q$ between adjacent charges on one geometry divided by the sum of the DFT secants, over 81 such pairs.
Along molecular dynamics at zero field, the dipole, the Born charges and the Raman polarizability are exact automatic derivatives at $\mathbf{E}=0$, and the polarizability in $\epsilon_\infty$ is a central difference of the dipole.
In the water field and charge models and the bismuth models, automatic derivatives agree with finite differences of the same model, and energies, forces and responses transform correctly under joint rotations and inversions of atoms, cell and field (Supplementary Note~6).

The response of a slab is read from the force that the applied field exerts on each Ti at fixed atoms, $\phi_\mathrm{Ti}=\delta f_{\mathrm{Ti},z}/(Z^*_\mathrm{Ti}\,\delta E_\mathrm{vac})$, averaged over the Ti of the two outer TiO$_2$ layers (surface), the next two (subsurface) or the central one (interior), with $Z^*_\mathrm{Ti}=7.67$~e the $zz$ Born charge of Ti in bulk cubic BaTiO$_3$ at the same level of theory, the matching phase for the three slabs of Fig.~\ref{fig5}c, whose mean Ti-O offsets are below $0.03$~\AA{}.
The fraction $\phi_\mathrm{Ti}$ is the field at Ti in units of the applied field if the local Born charge equals the bulk one, and it includes any change of the local Born charge with $T_\mathrm{el}$.
The slabs are $16.5$~\AA{} thick.

\subsection*{Molecular dynamics and comparison with experiment}

\emph{Infrared and Raman spectra of water (Fig.~\ref{fig6}a,b).}
Each of the three water field models ran 324 atoms in the 14.8~\AA{} training cell at zero field, 300~K and constant energy (Supplementary Notes~3 and~4 give the settings of every simulation).
The infrared spectrum is
\begin{equation}
n(\omega)\,\alpha(\omega)=\frac{1}{6\epsilon_0c\,\Omega k_\mathrm{B}T}\int\mathrm{d}t\,e^{-i\omega t}\langle\dot{\mathbf{M}}(0)\cdot\dot{\mathbf{M}}(t)\rangle,\qquad \dot{M}_b=\sum_{i,a}Z^*_{i,ab}v_{i,a},
\end{equation}
with $\alpha(\omega)$ the absorption coefficient, $T$ the mean kinetic temperature of each segment and $\langle\dot{\mathbf{M}}(0)\cdot\dot{\mathbf{M}}(t)\rangle$ the classical autocorrelation of the dipole derivative, taken with a 2~ps Hann window.
The harmonic quantum correction $x/(1-e^{-x})$, $x=\hbar\omega/k_\mathrm{B}T$~\cite{ramirez_quantum_2004}, cancels the factor $1-e^{-x}$ of the quantum line shape, so the expression needs no further factor.
Band intensities, the integrals of $n\alpha$ over the hydrogen-bond (100-320~cm$^{-1}$), libration (320-1,000), bend (1,450-1,850), association (1,850-2,800) and stretch (2,800-4,000~cm$^{-1}$) bands, are compared with those of $n\alpha=4\pi\tilde{\nu}nk$ from the optical constants of Bertie and Lan~\cite{bertie_infrared_1996}, smoothed with the same window.
DFT single-point calculations on 102 frames of these trajectories give Born-charge errors $0.28$-$0.40$ times each model's test error.
The anisotropic Raman spectrum is compared in the reduced form of ref.~\cite{morawietz_interplay_2018}, $R(\omega)\propto\omega^2\int\mathrm{d}t\,e^{-i\omega t}\langle\mathrm{Tr}[\boldsymbol{\alpha}'(0)\boldsymbol{\alpha}'(t)]\rangle$ with $\boldsymbol{\alpha}'$ the traceless polarizability.
The measured spectrum and the simulation of that reference (classical dynamics on a neural-network potential for revPBE-D3, with DFPT polarizabilities) are taken in the same reduced form as published, and all three are divided by their integrals over 100-4,000~cm$^{-1}$.

\emph{Dielectric constant of water (Fig.~\ref{fig6}c).}
With the conducting boundary conditions of the periodic labels, $\epsilon_\mathrm{s}=\epsilon_\infty+\langle|\mathbf{M}|^2\rangle/(3\epsilon_0\Omega k_\mathrm{B}T)$ and $\epsilon_\infty=1+\mathrm{Tr}\langle\boldsymbol{\alpha}\rangle/(3\epsilon_0\Omega)$, with the second moment pooled over the replicas of a model.
Hydrogen atoms carry the deuterium mass ($2.014$~u), which allows a $1$~fs time step and, in classical MD, leaves every static average unchanged.
Each cell is set to the density of liquid water at its temperature and $0.1$~MPa from the IAPWS-95 equation of state~\cite{wagner_iapws_2002} ($999.9$, $996.6$, $984.8$ and $960.6$~kg~m$^{-3}$ at $280$, $300$, $330$ and $370$~K).
The result is compared with the IAPWS formulation of the static dielectric constant~\cite{fernandez_formulation_1997} at the same temperatures and densities.
The relative slope is an unweighted fit of $\ln\epsilon_\mathrm{s}$ against $T$ over the four temperatures, with its uncertainty propagated from the larger of the replica and 20~ps block standard errors at each temperature.
The pooled second moment is unbiased in the liquid without a field, where $\langle\mathbf{M}\rangle=0$.
The models are trained without stresses, so all water simulations run at fixed volume.

\emph{Photoexcited bismuth at constant entropy (Fig.~\ref{fig6}d,e).} 
At constant electronic entropy $S_0$ the forces are $-(\partial F/\partial\mathbf{R})_{T_\mathrm{el}}$ at the $T_\mathrm{el}$ for which $S(\mathbf{R},T_\mathrm{el})=S_0$, the force of the isentropic limit of the model of Giret et al.~\cite{giret_entropy_2011}.
Along the A$_{1g}$ coordinate $u$ constant entropy stiffens the mode by $(\partial^2U/\partial u^2)_S-(\partial^2F/\partial u^2)_{T_\mathrm{el}}=T_\mathrm{el}(\partial S/\partial u)^2_{T_\mathrm{el}}/C_u$, with $C_u=T_\mathrm{el}(\partial S/\partial T_\mathrm{el})_u$.
The frequencies of Fig.~\ref{fig6}d come from the curvatures of quartic fits to the energy of the two-atom cell along $u$, $F$ at constant $T_\mathrm{el}$ and $F+T_\mathrm{el}S_0$ at constant entropy, for model and DFT alike, each divided by its own 300~K frequency and plotted against the displacement of its minimum.
The measured frequencies~\cite{fritz_ultrafast_2007}, divided by the unexcited $2.93$~THz, stand at their measured displacements.

The (111) intensity of Fig.~\ref{fig6}e comes from molecular dynamics of 128 atoms at constant electronic entropy, without electron-phonon coupling, with the three models.
The absorbed fluences of Fritz et al. are deposited in a 50~nm film as $\exp(-z/26~\mathrm{nm})$, the deposition depth fitted by Johnson et al.~\cite{johnson_nanoscale_2008}, fixed over the simulated $2.7$~ps; each 2~nm slice receives its energy as electronic entropy, and the kinematic intensities of the slices are summed.
A damped-cosine fit from $0.2$~ps, applied in the same way to simulation and digitized measurement, gives $2.4$~THz for the simulation and $2.8$~THz for the measurement at $1.2$~mJ~cm$^{-2}$.
Before the pump the static curvature of the models gives $2.88$~THz, against $2.87$~THz in DFT and $2.93$~THz measured.
Simulated and measured levels are means over $0.5$-$1.5$~ps.
The quasi-static levels, over $2.0$-$2.5$~ps, place the atoms of each slice at the constant-entropy minimum of DFT or of DIAL, with the slice's entropy from the model and a thermal factor from the lattice temperature of the molecular dynamics (Supplementary Fig.~\ref{sfig:bi} for every measured fluence).
DFT single-point calculations on 24 post-pump snapshots reproduce $T_\mathrm{el}$ to about 30~K, the free energy to $3$-$4$~meV per atom and the force along the A$_{1g}$ mode, which drives the (111) intensity, to $4$-$14$~meV/\AA{}.

\emph{(2$\bar{2}$0) Bragg intensity (Fig.~\ref{fig6}f).}
Two-temperature molecular dynamics of 1,024 atoms uses the three models, with two molecular dynamics seeds each.
The ions obey $m\dot{\mathbf{v}}=\mathbf{f}-m\gamma\mathbf{v}+\sqrt{2m\gamma k_\mathrm{B}T_\mathrm{el}}\,\boldsymbol{\xi}$ with $\gamma=G(T_\mathrm{el})\Omega/(3Nk_\mathrm{B})$, $\Omega$ the supercell volume and $\boldsymbol{\xi}$ unit Gaussian white noise, and the electrons, with one entropy for the supercell, obey $T_\mathrm{el}\dot{S}=P_\mathrm{pump}(t)-P_\mathrm{ion}$, with $P_\mathrm{ion}$ the power that friction and noise pass to the ions, on average $G(T_\mathrm{el})\Omega(T_\mathrm{el}-T_\mathrm{l})$ for a lattice temperature $T_\mathrm{l}$.
After each step $T_\mathrm{el}$ is solved again from the entropy at the new positions, and $C_\mathrm{e}$ comes from the model's $F$.
The coupling $G(T_\mathrm{el})$ of Arnaud and Giret~\cite{arnaud_electron_2013} is given to 4,000~K, above the peak $T_\mathrm{el}$ of 2,000-2,500~K.
A 200~fs pump deposits 0.025, 0.035 or 0.045~eV per atom uniformly in a 30~nm film, fractions 0.40, 0.57 and 0.73 of the incident 0.84~mJ~cm$^{-2}$ of Sciaini et al.~\cite{sciaini_electronic_2009}.
The absorbed fraction is a parameter of the comparison, estimated at 0.36 from the optical constants of the film and at about 0.7 from the lattice heating that Sciaini et al. infer from the same intensities.
The comparison uses the intensity drop at 10~ps.

\subsection*{Statistics}

Points are means of three models trained with different seeds, and bars or bands span their range.
The seed sets the initialization of the new layers, the validation split and the order of the batches.
Force errors are root-mean-square errors (RMSE) over atoms, components and frames, and energy errors RMSE over frames of the error per atom with no offset removed; $\mu$ and the OMol25 energies are scored by mean absolute errors.
The fraction of a response captured is $1-\mathrm{RMSE}/\mathrm{RMS}(x_\mathrm{DFT})$, with the RMS taken about zero.

\subsection*{Computational cost}

On five backbones the blocks add at most 4\% to the time per step (Extended Data Fig.~4), and MACE-POLAR-1M takes $2.9$ times as long per step as DIAL at 324 atoms.
These timings and the inset of Fig.~\ref{fig2}a are medians of 20 steps in single precision on one Intel Data Center GPU Max 1550 tile.
On one A100, with cuEquivariance kernels and a converter that keeps the blocks, a step of the charged water model at 2,592 atoms in single precision takes about 75~\textmu s per atom, on par with the MACE-MatPES checkpoint.
Fine-tuning a DIAL model takes about 1 A100 GPU-hour for bismuth and about 100 for charged water.

\newpage

\backmatter

\bmhead{Supplementary information}

The Supplementary Information contains six notes on the comparison models, the data sets and the simulations, with five figures and two tables.

\section*{Declarations}

\noindent\textbf{Funding:}
This work was performed using the National Energy Research Scientific Computing Center (NERSC), a Department of Energy User Facility under NERSC award BES-ERCAP 0035639. Computational resources were also provided by the Argonne Leadership Computing Facility (ALCF) under the Department of Energy's Innovative and Novel Computational Impact on Theory and Experiment (INCITE) program. This work was supported by the AMOS program within the U.S. Department of Energy, Office of Science, Basic Energy Sciences, Chemical Sciences, Geosciences, and Biosciences Division. This research was supported by DOE/Basic Energy Sciences under the Genesis Mission BES AI Pathfinder Program, ‘MAIQMag’. S.S.S., M.F.K. and T.L. acknowledge support by the U.S. Department of Energy, Office of Science, Office of Basic Energy Sciences under Contract No. DE-AC02-76SF00515. A.N. was supported by Office of Naval Research through a Multi-University Research Initiative (MURI) grant N00014-24-1-2313.
\\\\
\noindent\textbf{Competing interests:}
M.F.K. is a co-founder and chief scientist of Matter42 and holds equity in the company. The other authors declare no competing interests.
\\\\
\noindent\textbf{Data availability:}
The trained models of water with added electrons and in an electric field are available at \url{https://doi.org/10.5281/zenodo.25365192}~\cite{dial_zenodo}, together with the test sets on which they are evaluated and the ab initio molecular dynamics trajectories of charged water on which the charge model is trained, first released with ref.~\cite{sahel-schackis_equifilm_2026} (\url{https://doi.org/10.5281/zenodo.20067517}). The data are released under a CC BY 4.0 licence and the models under the Academic Software License of their MACE backbone.
\\\\
\noindent\textbf{Code availability:}
The code used in this work is available under the MIT licence at \url{https://doi.org/10.5281/zenodo.25365192}~\cite{dial_zenodo}. It contains the DIAL blocks for MACE, NequIP and Allegro, and a stand-alone module that adds the blocks to the standard MACE package, together with worked examples that fine-tune a model, evaluate it and compute responses from its derivatives.
\\\\
\noindent\textbf{Author contributions:}
S.S.S. developed the method and its implementation, performed the calculations and simulations, analyzed the data and wrote the manuscript. S.S.S., K.N. and T.L. discussed and interpreted the results. S.S.S., K.N., A.N., M.F.K. and T.L. contributed to the final version of the manuscript.

\clearpage
 
\bibliography{sn-bibliography}

% ---- Extended Data
\clearpage
\setcounter{figure}{0}
\renewcommand{\figurename}{Extended Data Fig.}

\begin{figure}[p]
\centering
\includegraphics[width=130.7mm]{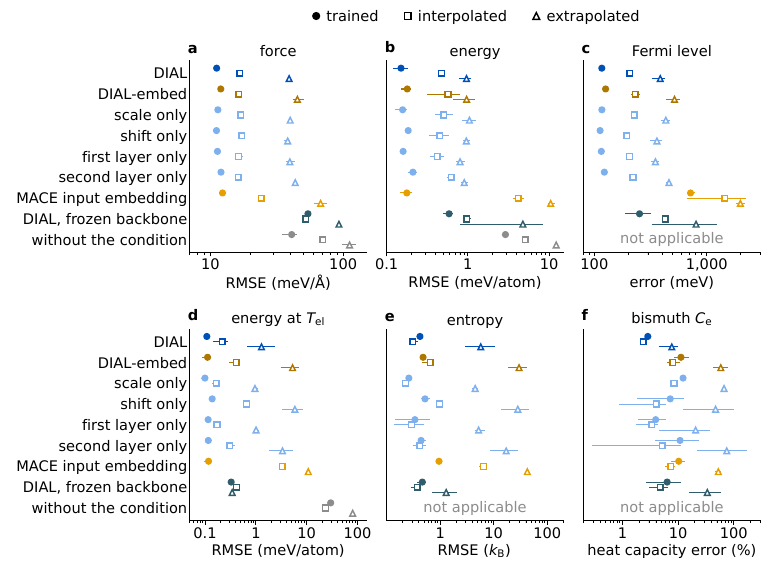}
\caption{\textbf{Simpler forms of the block match DIAL for added charge but are less reliable at electronic temperature.}
All models are fine-tuned from MACE-MatPES on the same data.
Scale only and shift only keep one term of the block, and first layer only and second layer only keep the block in one interaction layer.
DIAL-embed feeds the scaled condition once to the input embedding, and MACE input embedding is MACE's built-in embedding of the raw condition.
In DIAL, frozen backbone, the blocks train and the pretrained weights of the backbone stay fixed.
Without the condition, every weight is fine-tuned with no block and no condition input, so the model has no Fermi level, entropy or heat capacity (not applicable in \textbf{c}, \textbf{e} and \textbf{f}).
\textbf{a},\textbf{b}, Water with added electrons, force (\textbf{a}) and energy (\textbf{b}) RMSE on the test trajectories.
\textbf{c}, Fermi level, mean $|\mu-E_\mathrm{F}|$ with $\mu=\partial F/\partial q$ on 145 held-out points.
\textbf{d},\textbf{e}, Water at electronic temperature, energy (\textbf{d}) and entropy (\textbf{e}) RMSE on the 24 test geometries.
\textbf{f}, Electronic heat capacity of bismuth from models trained on energies and forces alone, mean over the test cells of $|C_\mathrm{e}-C_\mathrm{e}^\mathrm{DFT}|/C_\mathrm{e}^\mathrm{DFT}$.
Filled circles are trained conditions, open squares interpolated ones and open triangles extrapolated ones (18 and 20e, 17,000~K for water and 7,500~K for bismuth).
Points are means of three models and bars span the lowest to the highest model.}
\label{edfig:ablation}
\end{figure}

\begin{figure}[p]
\centering
\includegraphics[width=130.7mm]{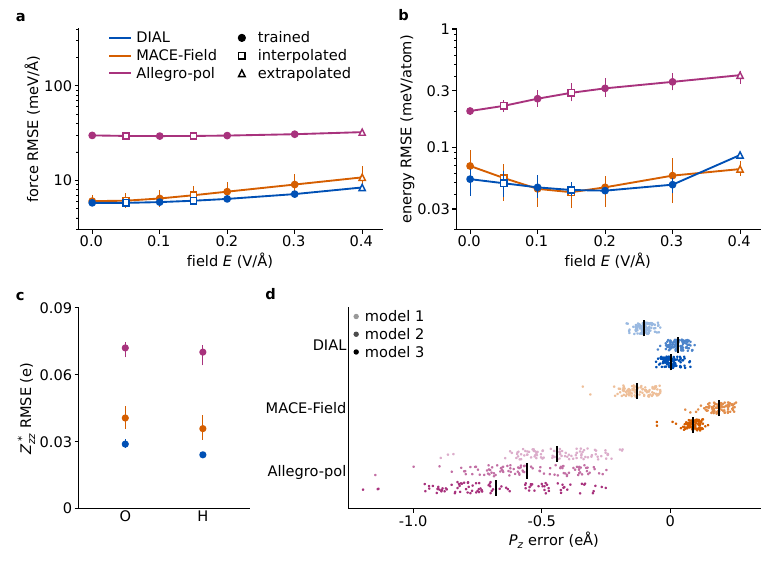}
\caption{\textbf{DIAL, MACE-Field and Allegro-pol on water in a static field.}
MACE-Field couples the field to the same MACE-MatPES foundation model in its own way, and Allegro-pol is trained from scratch.
All three learn from the same energies and forces, with three models of each.
\textbf{a},\textbf{b}, Force (\textbf{a}) and energy (\textbf{b}) RMSE on the 98 held-out geometries at trained, interpolated and extrapolated fields along $z$.
\textbf{c}, RMSE of the Born charge $Z^*_{zz}$ of O and H on the same geometries, from the change of the forces between 0 and 0.10~V/\AA{}.
\textbf{d}, Error of the cell dipole $\Omega P_z$ on 97 of the geometries, with one row per method.
Dots are geometries, the three shades the three models of a method and the ticks each model's mean error.
Allegro-pol carries an offset of $-0.44$, $-0.56$ and $-0.68$~e\AA{} in its three models, DIAL $-0.10$, $+0.03$ and $0.00$~e\AA{} and MACE-Field $-0.13$, $+0.19$ and $+0.09$~e\AA{}.
A constant offset of the dipole changes none of its derivatives.
Points in \textbf{a}-\textbf{c} are means of three models and bars span the lowest to the highest model.}
\label{edfig:field}
\end{figure}

\begin{figure}[p]
\centering
\includegraphics[width=130.7mm]{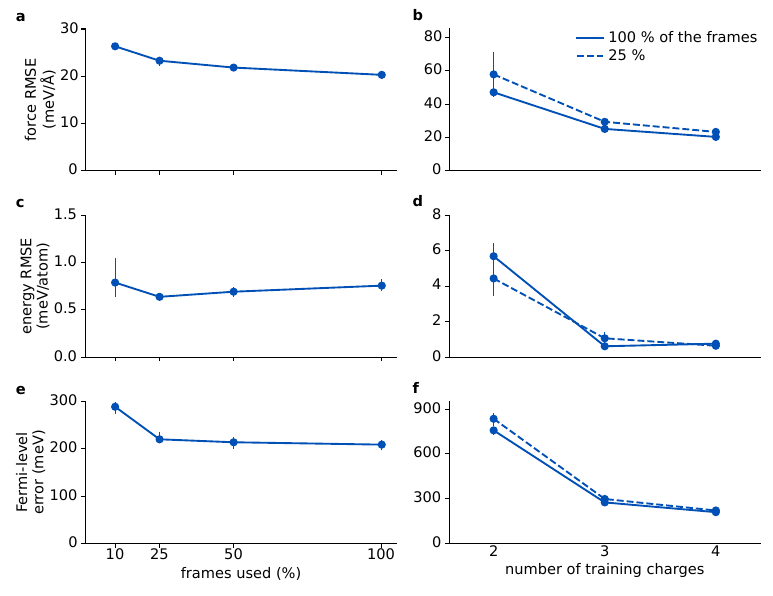}
\caption{\textbf{The training charges, not the number of frames, set the derivative.}
Water with added electrons, DIAL on MACE-MatPES.
\textbf{a},\textbf{b}, Force RMSE at the untrained charges against the share of the frames used at the four training charges 0, 6, 10 and 16e (\textbf{a}) and against the number of training charges, for models trained at 0 and 16e, at 0, 10 and 16e and at all four (\textbf{b}).
\textbf{c},\textbf{d}, Energy RMSE at the untrained charges against the same two quantities.
\textbf{e},\textbf{f}, Error of the Fermi level, the mean $|\mu-E_\mathrm{F}|$ over the 145 held-out points, against the same two quantities.
Points are means of three models and bars span the lowest to the highest model.}
\label{edfig:data}
\end{figure}

\begin{figure}[p]
\centering
\includegraphics[width=130.7mm]{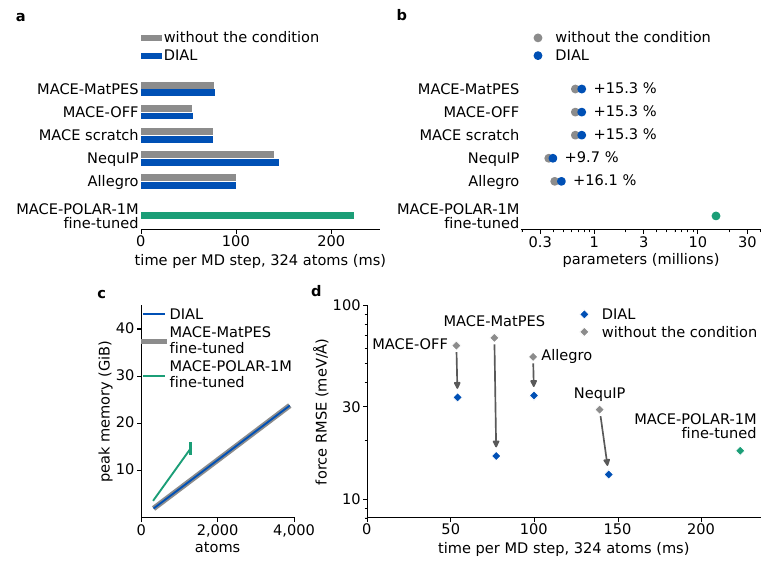}
\caption{\textbf{DIAL adds 10-16\% to the parameters and at most 4\% to the time per step, and lowers the error on every backbone.}
All times are for water on one tile of an Intel Max 1550 GPU, as the median of 20 molecular dynamics steps.
\textbf{a}, Time per molecular dynamics step at 324 atoms for each backbone without the condition and with DIAL, and for MACE-POLAR-1M fine-tuned.
\textbf{b}, Parameters of each backbone without the condition and with DIAL, with DIAL's share as the label.
\textbf{c}, Peak device memory against the number of atoms for MACE-MatPES with and without the condition and for MACE-POLAR-1M fine-tuned, which runs out of memory at 2,592 atoms.
\textbf{d}, Force RMSE on the water trajectories of Fig.~\ref{fig2}, as the median over the 11 charges, against the time per step at 324 atoms.
Arrows run from each backbone without the condition (grey, named at that point) to DIAL on it (blue).}
\label{edfig:cost}
\end{figure}

% ===== SUPPLEMENTARY MATERIALS =====
\clearpage
\begin{appendices}

\setcounter{figure}{0}\setcounter{table}{0}
\renewcommand{\figurename}{Supplementary Fig.}\renewcommand{\tablename}{Supplementary Table}
\renewcommand{\thefigure}{\arabic{figure}}\renewcommand{\thetable}{\arabic{table}}
 
\begin{center}
\section*{Supplementary Materials for\\ Foundation force fields as thermodynamic potentials}

Samuel Sahel-Schackis$^\ast$, Ken-ichi Nomura, Aiichiro Nakano, \\
Matthias F. Kling, Thomas Linker \\
\smallskip
\small $^\ast$Correspondence: \texttt{samss@slac.stanford.edu}
\end{center}
 
\bigskip
\subsection*{Contents}
Supplementary Note 1. Comparison models and training settings\\
Supplementary Note 2. Responses learned without labels\\
Supplementary Note 3. Water\\
Supplementary Note 4. Bismuth\\
Supplementary Note 5. BaTiO$_3$ and PbTiO$_3$\\
Supplementary Note 6. Checks of the learned free energy\\
Supplementary Figures 1-5\\
Supplementary Tables 1-2
 
\clearpage

\begin{table}[htbp]
\centering
\small
\caption{Training, validation and test frames of each data set, and the distance of the test frames from the nearest training frame.
The distance is the mean nearest-oxygen distance for water with $q$ or $\mathbf{E}$ and the root-mean-square displacement otherwise.
OMol25 is split by formula.}
\label{stab:data}
\begin{tabular}{lrrrl}
\toprule
Data set & Training & Validation & Test & Distance (\AA{}) \\
\midrule
Water, $q$ & 5,781 & 642 & 660 & 1.40-1.49 \\
Water, $q$, Fermi levels & 6,059 & 662 & 145 & 0.11-0.36 \\
Water, $T_\mathrm{el}$ & 1,076 & 117 & 504 & $\geq$0.42 \\
Water, $\mathbf{E}$ & 1,386 & 154 & 784 & 0.44-1.44 \\
Water, $q$ and $T_\mathrm{el}$ & 603 & 44 & 76 & 0.23-0.84 \\
Bi, $T_\mathrm{el}$ to 12,000~K & 260 & 28 & 209 & 0.06-0.20 \\
Bi, $T_\mathrm{el}$ to 6,000~K & 162 & 18 & 99 & 0.06-0.20 \\
Bi, $T_\mathrm{el}$ to 6,000~K, entropies & 162 & 18 & 132 & 0.06-0.20 \\
BaTiO$_3$, $q$ & 4,968 & 552 & 64 & $\geq$0.06 \\
BaTiO$_3$ slabs, $\mathbf{E}$ and $T_\mathrm{el}$ & 555 & 61 & 198 & 0.015-0.21 \\
BaTiO$_3$ slabs, further runs & 555 & 61 & 144 + 72 & 0.16-0.22 \\
PbTiO$_3$, $\mathbf{E}$ & 1,881 & 209 & 545 & 0.02-0.37 \\
OMol25, $q$ and $M$ & 4,259 & 473 & 268 & -- \\
\bottomrule
\end{tabular}
\end{table}

\section*{Supplementary Note 1. Comparison models and training settings}

This note compares the two forms of DIAL, the block in every layer and the input embedding (DIAL-embed), with reduced forms of the block and with other models.

MACE-Field ties DIAL on energies in all four held-out sets of water in a field: interpolated fields, the oblique field, the 98 test geometries and 0.40~V/\AA{}.
Its force errors, 5.5-12.7~meV/\AA{}, lie within 3~meV/\AA{} of the range of the three DIAL models (5.1-11.8~meV/\AA{}).
On the 98 test geometries its Born-charge error is comparable to DIAL's (0.036-0.046 against 0.027-0.031~e for O, and 0.031-0.042 against 0.024-0.025~e for H; Extended Data Fig.~2).
On 97 of them its polarizability error, 0.22-0.45~e\AA$^2$/V, overlaps DIAL's 0.28-0.57~e\AA$^2$/V.
Most of either is a constant offset of each model, without which the errors are 0.14-0.20 and 0.12-0.15~e\AA$^2$/V.

DIAL-embed feeds the condition to MACE's input embedding with DIAL's scaled input and zero start.
It matches the block on water with added electrons (Extended Data Fig.~1a-c) and on the two tests on which the main text compares DIAL with MACE's built-in input embedding.
On the entropy per added electron of the joint water model, DIAL-embed captures 51\% of the DFT variation, DIAL 45\% and the built-in embedding 12\% (Fig.~5b), and on the vertical ionization energy of OMol25 they err by 0.72, 0.68 and 1.57~eV (Fig.~5d).
On the shift of the Fermi level with electronic temperature, the Maxwell partner of the entropy per added electron, DIAL-embed captures 8\% and DIAL 29\%.
The scaled input and the zero start together thus account for the gap between DIAL and the built-in embedding on these tests.
The block is the more accurate form for temperature derivatives.
At 17,000~K every DIAL-embed model of water has a larger entropy error than every DIAL model (19-42 against 3.0-11~$k_\mathrm{B}$), and on the heat capacity of bismuth at 7,500~K DIAL-embed errs by 43-80\% against 4.5-10\% (Extended Data Fig.~1e,f).

Among the reduced forms of the block, shift alone falls behind on water at electronic temperature, with 2-5 times DIAL's energy error at interpolated temperatures, so the scale term carries the temperature dependence there (Extended Data Fig.~1d).
Scale alone falls behind on the heat capacity of bismuth (11-13\% against 2.6-3.0\% at the trained temperatures; Extended Data Fig.~1f).
The block in one layer only ties the full block on water with added electrons.
On the heat capacity of bismuth its models scatter more than DIAL's: 1.9-6.1\% in the first layer and 3.9-24\% in the second against 2.6-3.0\% at the trained temperatures, and 4.6-37\% and 22-176\% against 4.5-10\% at 7,500~K (Extended Data Fig.~1f).
With the backbone frozen and only the blocks trained, the force error at the trained charges is 4.9 times DIAL's (Extended Data Fig.~1a).

Linear interpolation in charge between four per-state models, each fine-tuned at one training charge, has 1.4-15 times DIAL's energy error at the interpolated charges (0.67-5.2 against 0.12-1.1~meV per atom, three models each).
DIAL is ahead in energy at 2, 4, 8 and 12e and ties at 14e, and in force it is ahead at 4, 8, 12 and 14e and ties at 2e.
With a tenth of the frames at the four training charges DIAL still errs less at untrained charges than the model without the condition trained on all of them (26 against 87~meV/\AA{} and 0.8 against 6.8~meV per atom), and its force error falls to 20~meV/\AA{} with all frames (Extended Data Fig.~3).

On the OMol25 set with spin ladders, a model conditioned on charge and spin errs by 36~meV per atom, against 65~meV per atom for a charge-only and a spin-only model added together, and on the energy differences within a spin ladder by 0.51 against 0.62~eV (means of three models).

Supplementary Table~\ref{stab:train} gives the training settings that depart from the recipe of the Methods.
Fermi-level and entropy labels enter the loss with weight 10 for Fermi levels and bismuth entropies, 7.8 for water entropies and $10^4$ for joint water entropies, each derivative taken with respect to the scaled condition input.

\begin{table}[htbp]
\centering
\caption{Training settings that depart from the recipe of the Methods.
Stage two sets the learning rate to 0.001 and the energy weight to 1,000, against a force weight of 100.
NequIP, Allegro and Allegro-pol train in one stage, NequIP and Allegro with energy and force weights of 1 and 100 and the learning rate halved after 25 epochs without improvement, Allegro-pol with weights of 1 and 1 and early stopping on its validation loss.
The OMol25 settings are shared by DIAL and its baselines.}
\label{stab:train}
\begin{tabular}{lrrrr}
\toprule
Models & Batch & Epochs & Stage two from & Learning rate \\
\midrule
DIAL, BaTiO$_3$ with added electrons & 8 & 20 & 15 & 0.01 \\
OMol25 models & 4 & 80 & 56 & 0.01 \\
MACE-POLAR-1M, fine-tuned & 4 & 200 & 150 & 0.0005 \\
NequIP (Fig.~2d) & 4 & 600 & -- & 0.005 \\
Allegro (Fig.~2d) & 2 & 600 & -- & 0.002 \\
Allegro-pol & 2 & 235-250 & -- & 0.001 \\
\bottomrule
\end{tabular}
\end{table}

\section*{Supplementary Note 2. Responses learned without labels}

\begin{figure}[htbp]
\centering
\includegraphics[width=120mm]{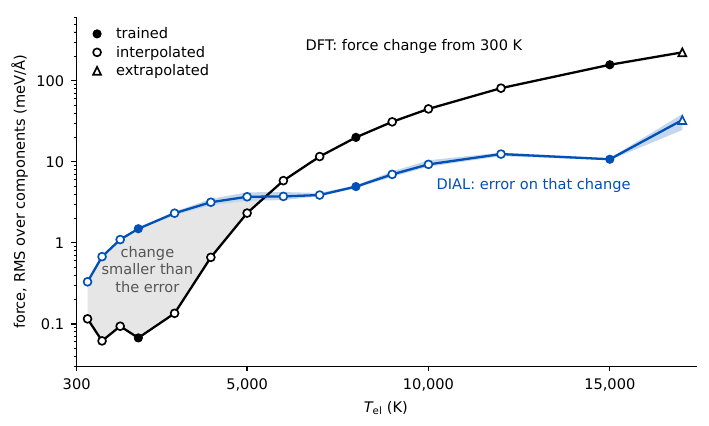}
\caption{Heating the electrons of water changes the forces by less than DIAL's error on that change below about 5,500~K.
Black, root-mean-square change of the DFT forces when the electrons are heated from 300~K to $T_\mathrm{el}$.
Blue, DIAL's root-mean-square error on that change.
Both are taken over the force components of the 24 test geometries.
Where the change is smaller than the error (grey), the model cannot resolve the effect of $T_\mathrm{el}$ on the forces; above about 5,500~K the change exceeds the error and the model follows it.}
\label{sfig:learn}
\end{figure}

A change in the labels that is smaller than the model's error on that change is not resolved, and a response without labels of its own is learned only through such changes in the energies and forces.
Water at electronic temperature shows this limit directly, because its gap leaves few electrons excited below several thousand kelvin (Supplementary Fig.~\ref{sfig:learn}).
Below about 5,500~K, heating the electrons changes the DFT forces by at most 2.3~meV/\AA{}, less than the model's error on that change, 0.3-4.2~meV/\AA{}.
Above 5,500~K the change grows to 160~meV/\AA{} at 15,000~K while the error stays at 3-13~meV/\AA{}, and the model follows it.

The slope of the chemical potential of water with charge, a second derivative of the energy, reaches 0.40-0.44 of the DFT slope from energies at the four training charges.
With the same energies at every charge from 0 to 20e, Fermi-level labels raise it from 0.58-0.64 to 0.86-0.91 (Fig.~4e).

The derivative of the polarizability with respect to the atomic positions sets the Raman intensities.
Its trace in the forces at 0.20~V/\AA{}, 1.8~meV/\AA{} on the test geometries, is comparable to the model's error on that trace, 1.2-1.6~meV/\AA{}.
The low-frequency Raman bands, which depend on this derivative, come out 1.6-2.1 times as intense as in the revPBE-D3 simulation of ref.~\cite{morawietz_interplay_2018}, which is itself 1.5-3.0 times as intense as measured in the two lowest bands (Fig.~6b).

For bismuth, the model of Fig.~4a places the heat capacity of each cell to 0.004-0.014~$k_\mathrm{B}$ per atom at 1,500 and 2,231~K, against 0.024-0.036 for the cell mean.

\section*{Supplementary Note 3. Water}

\emph{Data.} 
The water sets with added electrons and at electronic temperature use projector-augmented waves with a 550~eV cutoff and the $\Gamma$ point.
Every frame computed for this work used VASP 6.2.0, which at these settings reproduces 199 labels of the training trajectories of ref.~\cite{sahel-schackis_equifilm_2026} to 0.5~meV per cell.
The charged sets use Gaussian smearing of 0.05~eV, and the neutral frames are gapped, so the smearing does not affect them.
The test trajectories with added electrons are DFT molecular dynamics at the test charge with a Nos\'e thermostat at 300~K and a 0.5~fs step.
The test set of Fig.~2 is 11 runs, one at each even charge from 0 to 20e in the 14.8~\AA{} cell, each started from its own box of 108 molecules, melted with a classical water model and reset to the mean intramolecular geometry of the neutral training frames, and run at the test charge from its first step.
Each run is equilibrated at its charge for at least 200~fs, and the following 100~fs are scored.
All eleven runs settled, and their 60 scored frames each lie 1.40-1.49~\AA{} from every training frame.
The test geometries at electronic temperature come from trajectories with the electrons at $T_\mathrm{el}$ and the ions at 300~K, with the same thermostat and step.

\begin{figure}[htbp]
\centering
\includegraphics[width=120mm]{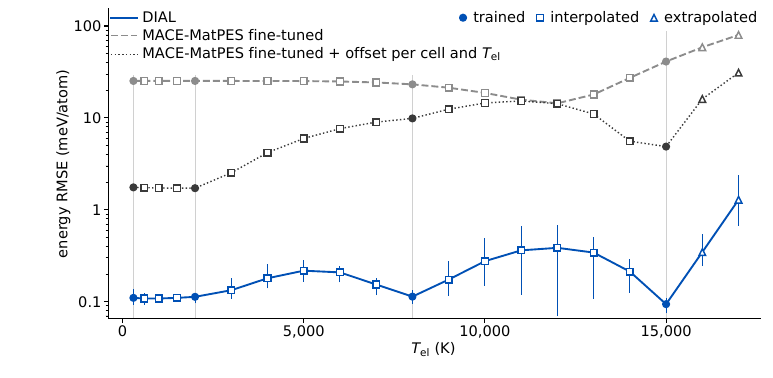}
\caption{A geometry-blind baseline with one energy offset per cell size and electronic temperature stays above DIAL at every temperature.
Energy RMSE on the 24 test geometries of water from 300 to 17,000~K, for DIAL (blue), MACE-MatPES fine-tuned (grey dashed) and that model with one energy offset per atom for each cell size and $T_\mathrm{el}$ (dark dotted).
The offsets are fitted on the validation frames at the four trained temperatures, marked by thin vertical lines, and interpolated linearly in $T_\mathrm{el}$.
Points are means of three models and bars span the lowest to the highest model.}
\label{sfig:offset}
\end{figure}

A geometry-blind baseline that adds to the model without the condition one energy offset per cell size and trained temperature errs by 1.7-31~meV per atom up to 17,000~K, 15-87 times DIAL's error (Supplementary Fig.~\ref{sfig:offset}).
The field set was sampled with a velocity-rescaling thermostat at 300~K, one run per field, and labeled with CP2K 2023.2, the DZVP-MOLOPT-SR basis with a 1,200~Ry density cutoff and a Berry-phase field at the $\Gamma$ point.
The joint training set adds to the grid cells 244 neutral frames at electronic temperature and 243 gapped frames at 0-16e and 300~K.

\begin{figure}[htbp]
\centering
\includegraphics[width=\textwidth]{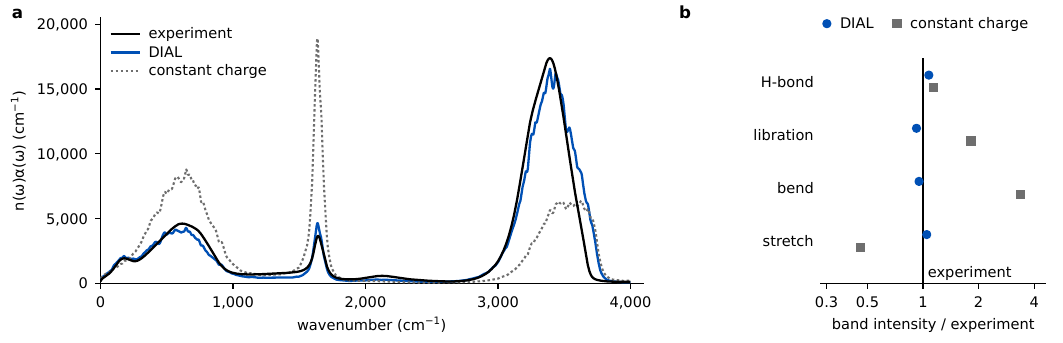}
\caption{Geometry-dependent Born charges give the infrared intensities of water.
\textbf{a}, Infrared absorption $n(\omega)\alpha(\omega)$ of water at 300~K from DIAL's Born charges and from one constant charge per element along the same trajectories, against experiment~\cite{bertie_infrared_1996}.
\textbf{b}, Intensity of the hydrogen-bond, libration, bend and stretch bands relative to experiment, for DIAL and the constant charge.
Spectra and intensities are means over the trajectories of the three models.
The constant charge is the mean DFT Born charge of the 98 field test geometries, $q_\mathrm{H}=0.52$~e and $q_\mathrm{O}=-2q_\mathrm{H}$.}
\label{sfig:ir}
\end{figure}

\emph{Spectra.} 
Each spectral run equilibrates for 20~ps with a Langevin thermostat at 300~K and then runs ten segments of 20~ps at constant energy, each after 2~ps with the thermostat, with the hydrogen mass and a 0.5~fs step.
The Raman spectrum uses the first eight segments.
With one constant charge per element, the bend band comes out 3.4 times and the stretch band 0.46 times as intense as measured, against 0.95 and 1.05 with DIAL's Born charges (Supplementary Fig.~\ref{sfig:ir}).
With the mean DFT charge of the zero-field frames instead, $q_\mathrm{H}=0.47$~e, the constant charge gives 2.7 times the measured bend and 0.37 of the stretch.

\emph{Dielectric constant.}
The dielectric runs use a BAOAB Langevin integrator with a 1~fs step and 24 replicas per model at each temperature, each with 25~ps of equilibration and 220~ps of production, and $\epsilon_\infty$ takes the central difference of the dipole at $\pm0.002$~V/\AA{}.
They give $\epsilon_\mathrm{s}=85.6$, 75.4, 64.0 and 53.8 at 280, 300, 330 and 370~K, against 85.2, 77.7, 67.7 and 56.3 measured~\cite{fernandez_formulation_1997}.

\section*{Supplementary Note 4. Bismuth}

\emph{Data.}
The bismuth labels use Quantum ESPRESSO 7.5 with projector-augmented waves, a 60~Ry cutoff and a $6\times6\times6$ $k$-point grid, on 16-atom supercells of the A7 structure (hexagonal $a=4.546$~\AA{}, $c=11.862$~\AA{}).
The geometry-blind energy baseline of bismuth errs by 4-26~meV per atom on the test cells from 300 to 12,000~K, against 0.23-0.41~meV per atom for DIAL (Fig.~3a).
The A$_{1g}$ curves of Fig.~6d use the two-atom cell at up to seven displacements, evaluated by the model every 50~K in $T_\mathrm{el}$ and every 0.025~$k_\mathrm{B}$ per cell in entropy, and by DFT, on a $12\times12\times12$ grid, at five temperatures up to 3,724~K.

\begin{figure}[htbp]
\centering
\includegraphics[width=\textwidth]{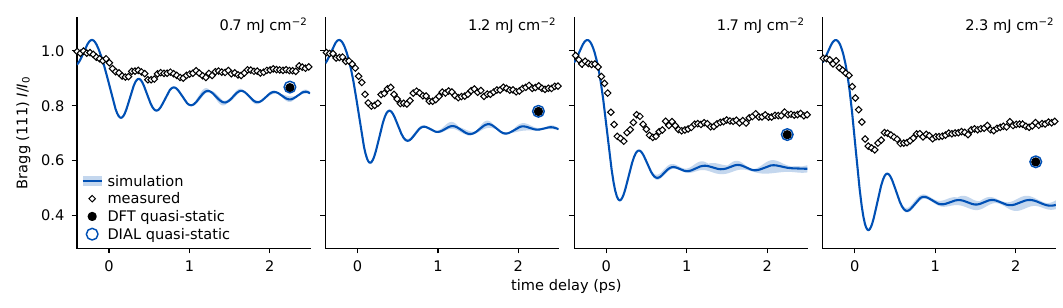}
\caption{DIAL and DFT give the same quasi-static (111) intensity of bismuth at every measured fluence.
(111) Bragg intensity after the pump from molecular dynamics at constant electronic entropy with the three models, four runs each, against the measured traces~\cite{fritz_ultrafast_2007} at absorbed fluences of 0.7, 1.2, 1.7 and 2.3~mJ~cm$^{-2}$.
Dots and rings mark the quasi-static levels of DFT and DIAL at the same entropy, over 2.0-2.5~ps.}
\label{sfig:bi}
\end{figure}

\emph{The (111) intensity.} 
The runs of Fig.~6e use a 2~fs step, 3~ps at 300~K and then the span from 0.4~ps before to 2.7~ps after the pump, at 15 levels of absorbed energy per atom, with four molecular-dynamics seeds for each model.
Each 2~nm slice of the film receives its energy as electronic entropy along a 70~fs ramp and takes the (111) amplitude interpolated linearly in absorbed energy between the 15 levels, and the summed intensity is convolved with the 149~fs resolution of the measurement and binned at 40~fs.
At each of the four measured fluences the quasi-static levels of DIAL and DFT, at the same entropy, agree to 0.002 in $I/I_0$ (Supplementary Fig.~\ref{sfig:bi}).
The quasi-static DFT displacement is 1.1-1.6 times the displacement derived from the measured traces, so part of the deeper drop of the simulated intensity comes from the DFT reference.

\emph{The $(2\bar{2}0)$ intensity.}
The two-temperature runs of Fig.~6f use a 4~fs step, 2~ps at 294~K and then the span from 2~ps before to 20~ps after the pump, with two molecular-dynamics seeds for each of the three models at each of three absorbed energies, and an unpumped control.
The intensity is the kinematic sum over the six equivalent reflections without the self term, normalized to its value before the pump and convolved with 346~fs, the 400~fs instrument response with the 200~fs pump removed in quadrature.

\section*{Supplementary Note 5. BaTiO$_3$ and PbTiO$_3$}

\emph{BaTiO$_3$ with added electrons.}
The cells use Quantum ESPRESSO 7.5 with GBRV ultrasoft pseudopotentials at 50~Ry, Marzari-Vanderbilt smearing of 0.01~Ry and $k$-point grids of $12\times12\times12$ for 5 atoms and $6\times6\times6$ for 40 atoms.
The training cells are seven fixed cells, cubic at the PBEsol lattice constant of 3.98~\AA{} and at $-1$, $+1$ and $+2$\% from it, and tetragonal at $c/a=1.012$, 1.024 and 1.035.
The relaxations of Fig.~2c start from Ti displaced along [001], [011] or [111] in the cubic cell at the PBEsol lattice constant, held fixed at every doping and keeping the symmetry of the start, as do the DFT relaxations they are compared with, and each energy is taken relative to the rhombohedral structure at the same doping.

\begin{figure}[htbp]
\centering
\includegraphics[width=\textwidth]{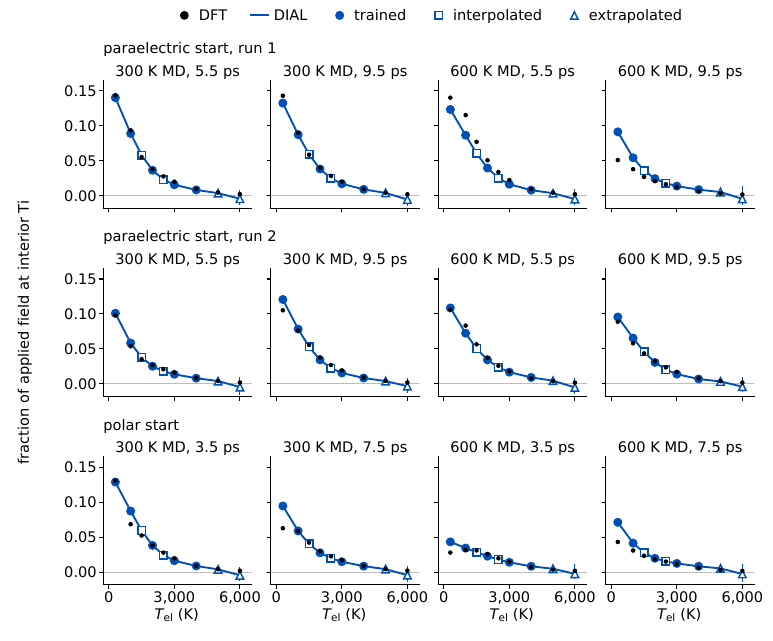}
\caption{The field at interior Ti falls with electronic temperature on twelve further BaTiO$_3$ slabs, shown one by one.
Fraction of the applied field at the interior Ti of each slab against $T_\mathrm{el}$, from DFT (black dots) and from the three DIAL slab models (blue line, their mean; bars, lowest to highest model).
Filled circles mark trained temperatures, open squares interpolated ones and open triangles extrapolated ones.
Rows 1 and 2 show eight slabs from four molecular-dynamics runs from the paraelectric start, at 300 and 600~K, taken after 5.5 and 9.5~ps.
Row 3 shows four slabs from two further runs started from a polarized slab, taken after 3.5 and 7.5~ps.
No slab was used in training.
In one slab of row 3 (600~K, 3.5~ps) the DFT response of the interior Ti at 300~K is 0.21~e, below the 0.3~e required for Fig.~5c, so it is shown but not counted.}
\label{sfig:slabs}
\end{figure}

\emph{Slabs.}
The slabs are TiO$_2$-terminated, with five TiO$_2$ and four BaO layers in a $3\times3$ in-plane cell (207 atoms, $11.9\times11.9\times50$~\AA{}), computed with CP2K 2023.2, the DZVP-MOLOPT-SR basis with a 1,000~Ry density cutoff and the $\Gamma$ point.
From 300 to 4,000~K the interior field of the three slabs of Fig.~5c falls 14.9-fold in DFT and 15.0-fold in DIAL.
On eight further slabs from four new molecular-dynamics runs (Supplementary Fig.~\ref{sfig:slabs}), the slab mean follows DFT within 0.005 of the applied field at every layer and temperature up to 4,000~K (0.006 on the slabs of Fig.~5c), and its interior field falls 12.8-fold in DFT and 13.7-fold in DIAL.
The field-only model, which does not read $T_\mathrm{el}$, differs by up to 0.079 on the slab mean.
The slabs of row 3 start polarized and screen part of the field already at 300~K; there DIAL follows DFT within 0.032 of the applied field.

\emph{PbTiO$_3$.} 
PbTiO$_3$ was computed with CP2K 2023.2, the DZVP-MOLOPT-SR basis with a 1,000~Ry density cutoff and the $\Gamma$ point, in $3\times3\times3$ cells of 135 atoms and $6\times3\times3$ cells of 270 atoms.

\section*{Supplementary Note 6. Checks of the learned free energy}

Joint rotations and inversions of atoms, cell and field leave the energy unchanged and rotate forces and responses with the system to residuals of order $10^{-13}$.
Automatic derivatives agree with central finite differences of the same model, to $1.1\times10^{-6}$~eV/\AA{} for forces and $2\times10^{-7}$ of their value for the dipole, polarizability and Born charges.
The two mixed derivatives $\partial f_i/\partial T_\mathrm{el}$ and $k_\mathrm{B}\,\partial S/\partial R_i$ of the bismuth models agree to $3\times10^{-6}$, as the Maxwell relation requires, and at zero field the energy is linear in a field of $10^{-5}$~V/\AA{}, the Born charges obey the acoustic sum rule and the polarizability is symmetric.
Molecular dynamics conserves energy to $0.0013$~meV per atom per ps in water, and the energy balance of the pumped bismuth runs holds to $1.3\times10^{-4}$ of the absorbed energy at constant entropy and to $0.0017$ in the two-temperature runs.
 
\end{appendices}

\end{document}